\documentclass[a4paper,11pt]{article}
\usepackage{jcappub}
\usepackage{lineno}
\usepackage{subcaption}
\usepackage{soul}
\usepackage{graphicx}
\usepackage{float}
\usepackage{cleveref}
\usepackage{xspace}
\usepackage{comment}
\usepackage{xcolor}

\newcommand{\bb}{0$\nu\beta\beta$\xspace}

\newcommand{\cupido}{CUPID-0\xspace}

\newcommand{\alfa}{$\alpha$\xspace}
\newcommand{\bg}{$\beta/\gamma$\xspace}

\newcommand{\MM}{\ensuremath{M2_{\beta/\gamma}}\xspace}

\title{\boldmath Search for Solar Axions with CUPID-0}

\author[a]{O.~Azzolini}
\author[b]{J.W.~Beeman}
\author[c,d]{F.~Bellini}
\author[e]{M.~Beretta}
\author[e]{M.~Biassoni}
\author[f,e]{C.~Brofferio}
\author[g]{C.~Bucci} 
\author[f,e]{S.~Capelli}
\author[h,i]{V.~Caracciolo} 
\author[d]{L.~Cardani}
\author[e]{P.~Carniti}
\author[d]{N.~Casali}
\author[j]{E.~Celi}
\author[f,e]{D.~Chiesa}
\author[e]{M.~Clemenza}
\author[d,k]{I.~Colantoni}
\author[e]{O.~Cremonesi}
\author[d]{A.~Cruciani}
\author[g]{A.~D'Addabbo} 
\author[d]{I.~Dafinei}
\author[l,m]{S.~Di~Domizio}
\author[d,n]{F.~Ferroni}
\author[f,e]{L.~Gironi}
\author[o]{A.~Giuliani}
\author[g]{P.~Gorla} 
\author[e]{C.~Gotti}
\author[a]{G.~Keppel}
\author[p]{M.~Martinez}
\author[n,g]{S.~Nagorny}
\author[f,e]{M.~Nastasi}
\author[g]{S.~Nisi}
\author[q]{C.~Nones}
\author[g]{D.~Orlandi}
\author[n,g]{L.~Pagnanini}
\author[l,m]{M.~Pallavicini}
\author[f,e]{L.~Pattavina}
\author[f,e]{M.~Pavan}
\author[e]{G.~Pessina}
\author[c,d]{L.~Petrillo}
\author[d]{V.~Pettinacci}
\author[c,d]{S.~Pietrarota}
\author[g]{S.~Pirro}
\author[e]{S.~Pozzi}
\author[f,g]{E.~Previtali}
\author[g]{A.~Puiu}
\author[d]{A.~Ressa}
\author[g,r]{C.~Rusconi}
\author[s]{K.~Sch\"affner}
\author[d]{C.~Tomei}
\author[c,d]{M.~Vignati}
\author[q]{A.~S.~Zolotarova}

\collaboration{The CUPID-0 Collaboration}

\affiliation[a]{INFN - Laboratori Nazionali di Legnaro, I-35020 Legnaro (Pd), Italy}
\affiliation[b]{Lawrence Berkeley National Laboratory, Berkeley, California 94720, USA}
\affiliation[c]{Dipartimento di Fisica, Sapienza Universit\`a di Roma, 00185 Roma, Italy}
\affiliation[d]{INFN, Sezione di Roma, 00185 Roma, Italy}
\affiliation[e]{INFN, Sezione di Milano - Bicocca, I-20126 Milano, Italy}
\affiliation[f]{Dipartimento di Fisica ``Giuseppe Occhialini", Università degli Studi di Milano-Bicocca, 20126 Milano, Italia}
\affiliation[g]{INFN - Laboratori Nazionali del Gran Sasso, I-67100 Assergi (Aq), Italy}
\affiliation[h]{Dipartimento di Fisica, Universit\`a di Roma Tor Vergata, I-00133 Roma, Italy}
\affiliation[i]{INFN, Sezione di Roma Tor Vergata, I-00133 Roma, Italy}
\affiliation[j]{Department of Physics and Astronomy, Northwestern University, IL, USA}
\affiliation[k]{Consiglio Nazionale delle Ricerche, Istituto di Nanotecnologia, c/o Dip. Fisica, Sapienza Università di Roma, 00185 Rome, Italy}
\affiliation[l]{INFN - Sezione di Genova, I-16146 Genova, Italy}
\affiliation[m]{Dipartimento di Fisica, Universit\`a di Genova, I-16146 Genova, Italy}
\affiliation[n]{Gran Sasso Science Institute, 67100 L'Aquila, Italy}
\affiliation[o]{CNRS/CSNSM, Centre de Sciences Nucl\'eaires et de Sciences de la Mati\`ere, 91405 Orsay, France}
\affiliation[p]{Centro de Astropartículas y Física de Altas Energías, Universidad de Zaragoza, and ARAID, Fundación Agencia Aragonesa para la Investigación y el Desarrollo, Gobierno de Aragón,
Zaragoza 50018, Spain}
\affiliation[q]{IRFU, CEA, Universit\'e Paris-Saclay, F-91191 Gif-sur-Yvette, France}
\affiliation[r]{Department of Physics and Astronomy, University of South Carolina, Columbia, SC 29208, USA}
\affiliation[s]{Max-Planck-Institut f{\"u}r Physik, 85748 Garching, Germany}

\emailAdd{livia.petrillo@roma1.infn.it}
\emailAdd{alberto.ressa@roma1.infn.it}

\abstract{A search for 5.493 MeV solar axions produced in the nuclear reaction $p+d\rightarrow{}^3\mathrm{He}+a$ is presented using a ZnSe exposure of 15.69 kg$\cdot$yr collected with the CUPID-0 scintillating cryogenic calorimeters. The particle identification capability, the segmented detector structure and the use of a muon veto offer the opportunity to search for the signal in nearly background-free conditions. The developed data analysis combines axioelectric absorption, Compton conversion, and axion-induced pair production to enhance the sensitivity to solar axions.  
A Bayesian approach reveals no evidence of an axion signal in the measured energy spectra. In the massless axion limit, a 90\% credible upper limit on the isovector axion–nucleon and axion–electron couplings of $\left|g_{aN}^{(3)}g_{ae}\right|<6.5\times10^{-11}$ is obtained. The search extends to axion masses up to 5 MeV using axioelectric absorption and Compton conversion, owing to the limited validity of the adopted pair-production approximation. The result provides the strongest constraint on pp-chain solar axions achieved with solid-state detectors, representing the first dedicated experimental search for axion-induced pair production.}

\keywords{solar axions, double beta decay, scintillating cryogenic calorimeters, CUPID-0}
\begin{document}
\maketitle
\flushbottom

\section{Introduction}\label{sec:intro}
Axions were first introduced to solve the strong CP problem: the strong interaction appears to conserve the combined symmetry of charge conjugation and parity (CP), although the QCD Lagrangian violates it, providing no natural explanation for its suppression. The Peccei-Quinn mechanism addresses this problem by introducing a spontaneously broken global $U(1)$ symmetry \cite{pecceiquinn}, whose associated pseudo-Nambu-Goldstone boson is the axion. Beyond their role in solving the strong CP problem, axions have gained attention because they also constitute well-motivated dark matter candidates, as they are neutral, long-lived, and feebly interacting particles.

\noindent Although the original Peccei-Quinn axion has been experimentally ruled out \cite{beringerj}, the mechanism remains highly relevant as it provides the theoretical framework for axion physics and supports the construction of a variety of modified models, motivating searches over a broader range of axion masses and couplings.
In these models, often referred to as QCD axion models, such as
KSVZ~\cite{Kim1979,Shifman1980} and DFSZ~\cite{Dine1981,Zhitnitsky1980}, both the mass and the couplings to Standard Model particles are related to the axion decay constant $f_a$. The axion mass is related to the Peccei-Quinn symmetry-breaking scale $f_a$ by
\begin{equation}
m_a \simeq
5.7\,\mu\mathrm{eV}
\left(\frac{10^{12}\,\mathrm{GeV}}{f_a}\right).
\label{eq:axion_mass}
\end{equation}

\noindent More generally, axion-like particles (ALPs), proposed to address the dark matter puzzle, can have similar interactions without obeying the QCD axion mass-coupling relations. This search treats the mass and relevant couplings as independent parameters; throughout this work, the term `axion' refers to both QCD axions and ALPs.\\
Axions could be produced in the Sun through thermal processes or nuclear reactions. This work targets the monochromatic axion signal at $E_a \simeq$5.493 MeV originating from the $p+d\rightarrow{}^3\mathrm{He}+\gamma$ reaction in the solar pp-chain, when an axion is emitted in place of the photon. \\
Production through this channel depends on the isovector axion-nucleon coupling $g_{aN}^{(3)}$, while detection, which can occur through axioelectric absorption, Compton conversion, and axion-induced pair production, depends on the axion-electron coupling $g_{ae}$. The contribution of pair production at MeV energies has recently been proposed in Ref.~\cite{axioninducedpairproduction}.\\
The axion's energy lies above the main natural $\gamma$-induced background, making it a favourable target for a search with scintillating cryogenic calorimeters. This technology, operated in underground, low-background facilities, enables this search to be performed under nearly background-free conditions by discriminating the dominant background induced by $\alpha$ particles.\\

\noindent Previous searches for this solar axion line have been performed with Bi$_{4}$Ge$_{3}$O$_{12}$ (BGO) scintillating detectors \cite{BGO, Derbin_2010} and large scale experiments such as Borexino \cite{Borexino2025, Borexino2013}. CUPID-0 provides a complementary search using an array of Zn$^{82}$Se scintillating cryogenic calorimeters. Its simultaneous heat and light readout enables rejection of $\alpha$ backgrounds, while its segmentation allows energy deposits shared between crystals to be reconstructed. We exploit these capabilities by investigating the single-crystal and summed two-crystal energy spectra simultaneously to constrain the coupling product $|g_{aN}^{(3)}g_{ae}|$ as a function of the axion mass. Moreover, the CUPID-0 compound characteristics, as discussed below, make this experiment particularly sensitive to the recently investigated axion-induced pair production.\\
To our knowledge, no dedicated experimental search for solar axions through axion-induced pair production has yet been reported. Recently published studies \cite{axioninducedpairproduction, feng2026probing549mevsolar} have addressed this channel through sensitivity projections and reinterpretations of published experimental limits; these studies highlight its relevance for ALP searches, as it can dominate detection particularly in high-$Z$ targets.

\section{Solar Axion Production and Detection}\label{sec:axions}

The solar axion signal considered in this work depends on the axion couplings to nucleons and electrons, which appear in the Lagrangian through the interaction terms
\begin{equation}
    \mathcal{L}_{\text{int}} \supset -i g_{ae} a \overline{e}\gamma^5 e
    \,-\, i a \overline{N}\gamma^5
    (g^{(0)}_{aN} \,+\, \sigma_3 g^{(3)}_{aN}) N,
    \label{axionlagrangiang0g3}
\end{equation}
where $g_{ae}$ is the axion-electron coupling, $g_{aN}^{(0)}$ and $g_{aN}^{(3)}$ are the isoscalar and isovector axion-nucleon couplings, and $\sigma_3$ is the third Pauli matrix acting on 
the nucleon doublet $N=(n,p)^T$ \cite{axioninducedpairproduction}. 
All couplings are dimensionless. With this convention, the 
neutron and proton couplings to axions are $g_{an}=g_{aN}^{(0)}+g_{aN}^{(3)}$ and $g_{ap}=g_{aN}^{(0)}-g_{aN}^{(3)}$, 
respectively.\\
For QCD axions, the mass is  related to the decay constant $f_a$ by \Cref{eq:axion_mass}
. The results derived in this work do not impose these relations and instead treat $m_a$, $g_{ae}$, and $g_{aN}^{(3)}$ as independent parameters.\\
As mentioned above, we focus on the following reaction:
\begin{equation}
p+d\rightarrow{}^3\mathrm{He}+a,
\end{equation}
possibly occurring in the solar proton-proton chain and producing a flux of $E_a\simeq5.493\,\mathrm{MeV}$ axions. The flux of axions produced by this mechanism ($\Phi_{a0}$) is well constrained by that of solar neutrinos emitted in the pp-chain ($\Phi_{\nu_{pp}}$), namely:
\begin{equation}
\Phi_{a0}=
\frac{\Gamma_a}{\Gamma_\gamma}\,\Phi_{\nu_{pp}},
\label{eqflux}
\end{equation}
where $\Phi_{\nu_{pp}}=6.0\times10^{10}\,\mathrm{cm}^{-2}\,\mathrm{s}^{-1}$, and $\Gamma_a/\Gamma_\gamma$ is the ratio of axion to photon emission rates. Following the formalism of Refs. \cite{Donnelly1978DoAxionsExist?,AvignoneIII1988}, this ratio can be expressed as:
\begin{equation}
\frac{\Gamma_a}{\Gamma_\gamma}
\simeq
0.54\left(g_{aN}^{(3)}\right)^2
\left(\frac{k_a}{k_\gamma}\right)^3,
\label{eqgamma}
\end{equation}
where $k_a$ and $k_\gamma$ are the axion and photon momenta. Axion decay into two photons while traveling to Earth causes negligible attenuation of the flux according to current limits on the axion-to-photon coupling constant ($g_{a \gamma}< 10^{-9}$ GeV$^{-1}$) \cite{Derbin_2010, BGO}. On the contrary, for axion masses above twice the electron mass, the decay into an electron-positron pair significantly damps the flux, i.e. less than 90\% of axions reach the Earth, for $g_{ae}>$ (10$^{-12}$ -- 10$^{-11}$), limiting the experiment's sensitivity \cite{Derbin_2010}. The absorption of axions in the Sun through the interaction with nucleons, electrons and photons is negligible for $g_{ae}<$10$^{-6}$, $g_{a \gamma}<$10$^{-4}$ GeV$^{-1}$ and $g_{aN}<$10$^{-3}$.

\begin{figure}[htbp]
\centering
\includegraphics[width=0.30\textwidth]{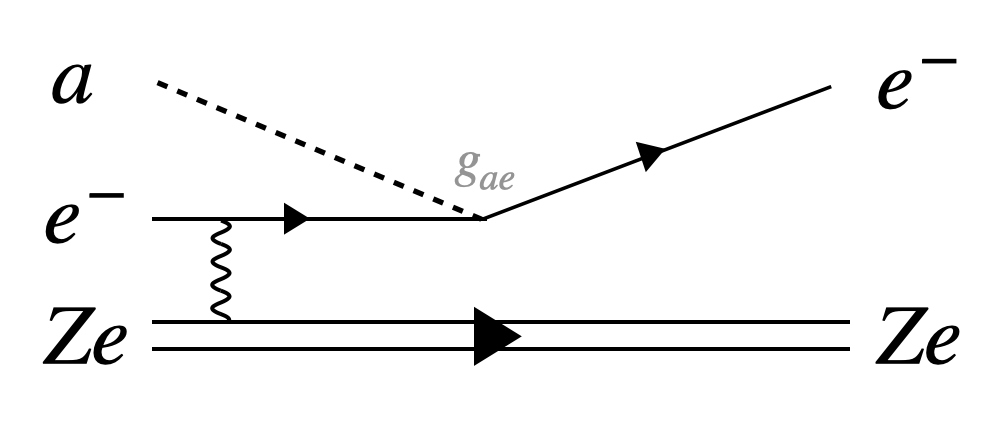}\hfill
\includegraphics[width=0.25\textwidth]{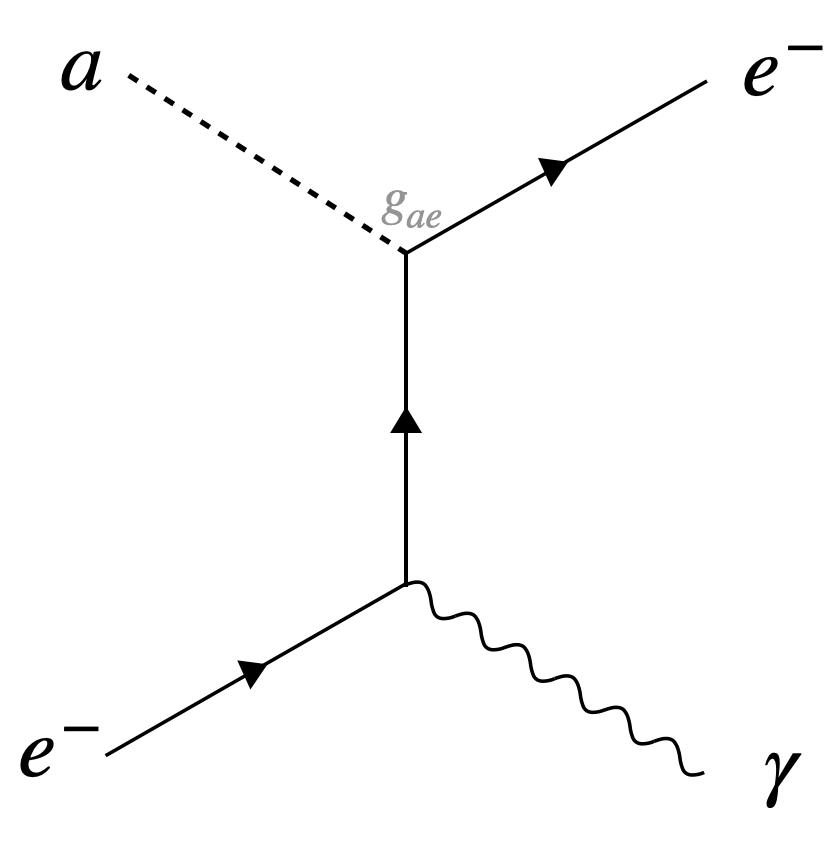}\hfill
\includegraphics[width=0.30\textwidth]{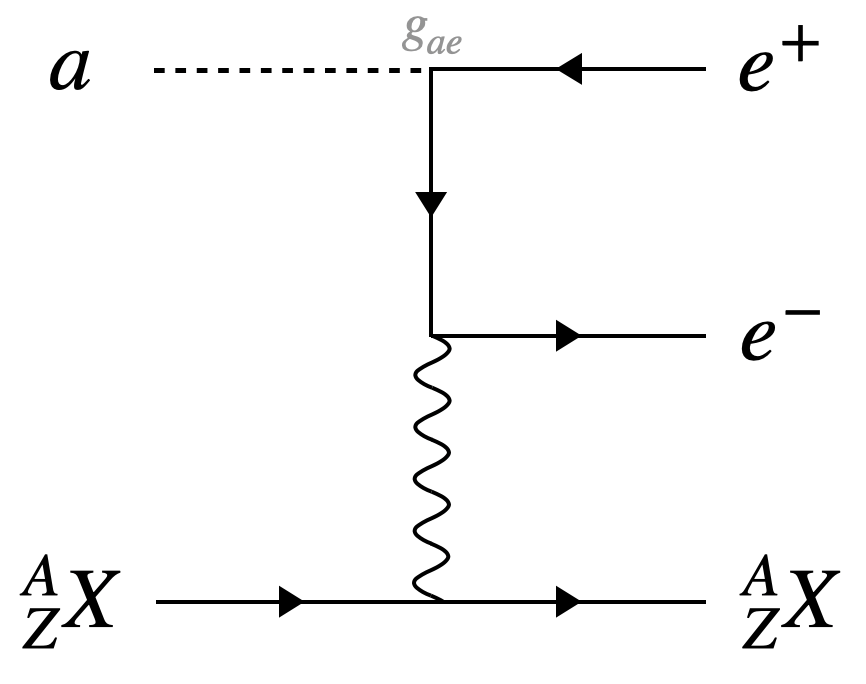}
\caption{Feynman diagrams for axioelectric absorption (left), Compton conversion (centre), and axion-induced pair production (right).}
\label{fig:feyn}
\end{figure}

\noindent Solar axions can deposit energy in ZnSe through axioelectric absorption,  axion-induced inverse Compton conversion, and axion-induced pair production. The corresponding Feynman diagrams are shown in \Cref{fig:feyn}. The cross sections of all three processes are proportional to \(g_{ae}^2\), while their dependence on axion energy and mass determines the relative contributions to the signal.

\noindent In the axioelectric effect, the axion can be absorbed by the atom by interacting with a bound electron, which is then emitted with kinetic energy $T_e=E_a-E_b$, where $E_b$ is the 
binding energy. We use the high-energy 
cross section expression 
of Ref. \cite{BGO}, which includes the electron binding energy. The adopted expression is given in Appendix~\ref{app}.\\
Compton conversion transforms an axion into a photon through its interaction with an electron.
The outgoing photon and recoil electron share the energy of the incident axion.  The cross section is evaluated using the expression in Ref. \cite{axioninducedpairproduction}, reported in Appendix~\ref{app}.\\
Axion-induced pair production creates an electron-positron pair in the Coulomb field of a nucleus. In the low-mass limit, $m_a\ll m_e$, the cross section can be related to the photon-induced pair-production cross section $\sigma_{\gamma ee}$ through~\cite{axioninducedpairproduction}
\begin{equation}
\sigma_{PP}(E_a)\simeq
2.6\,\frac{g_{ae}^2}{4\pi\alpha}\,
\sigma_{\gamma ee}(E_a).
\label{eq}
\end{equation}
This approximation does not  hold outside the $m_a\ll m_e$ regime and cannot be extrapolated over the full  accessible mass range. For this reason, outside the low-mass regime, only axioelectric and Compton interactions are taken into account in this study.\\
\begin{figure}[htbp]
\centering
\begin{subfigure}[b]{0.49\textwidth}
\centering
\includegraphics[width=\textwidth]{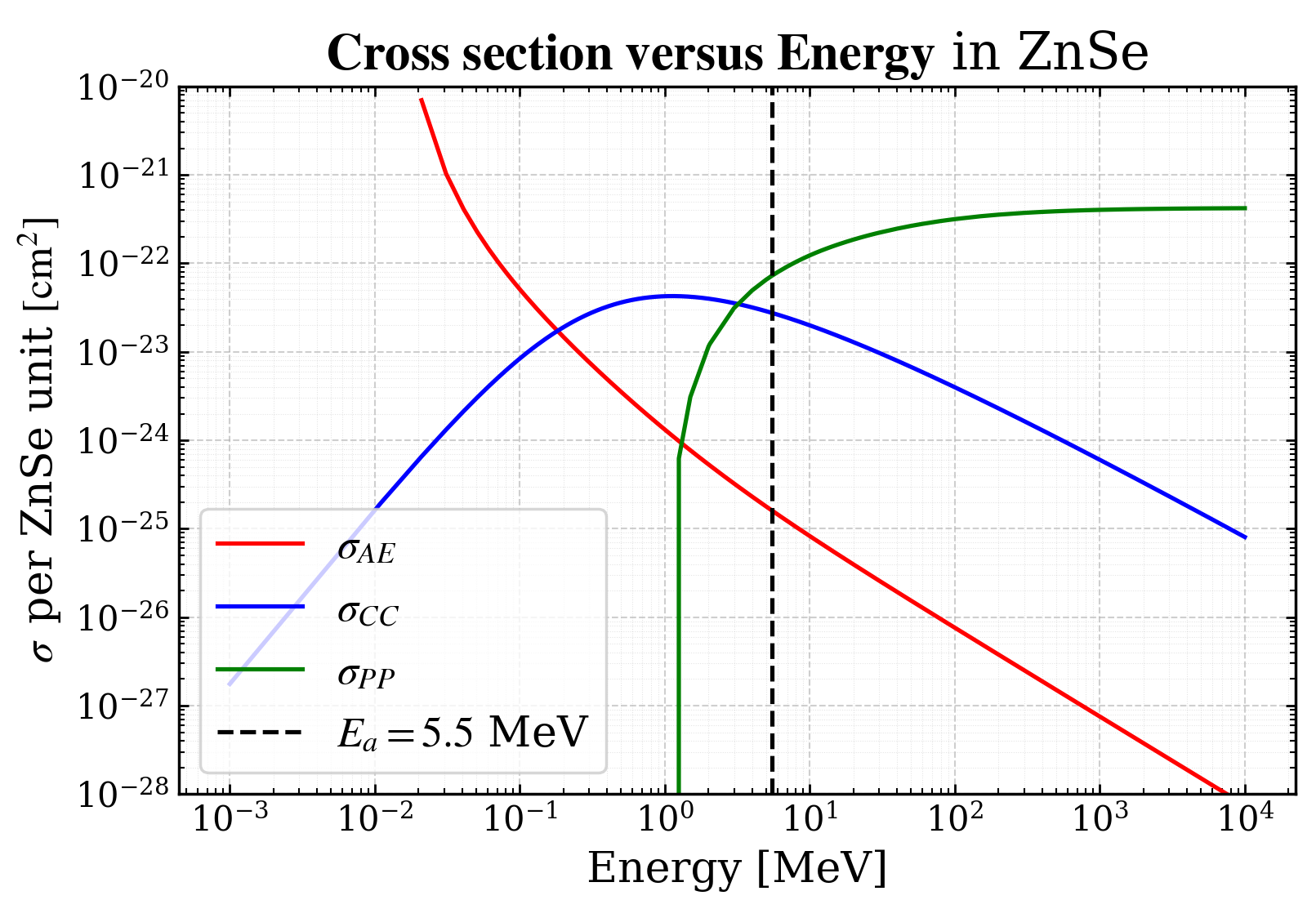}
\caption{Energy dependence at $m_a=10^{-4}\,\mathrm{MeV}$.}
\label{fig}
\end{subfigure}\hfill
\begin{subfigure}[b]{0.49\textwidth}
\centering
\includegraphics[width=\textwidth]{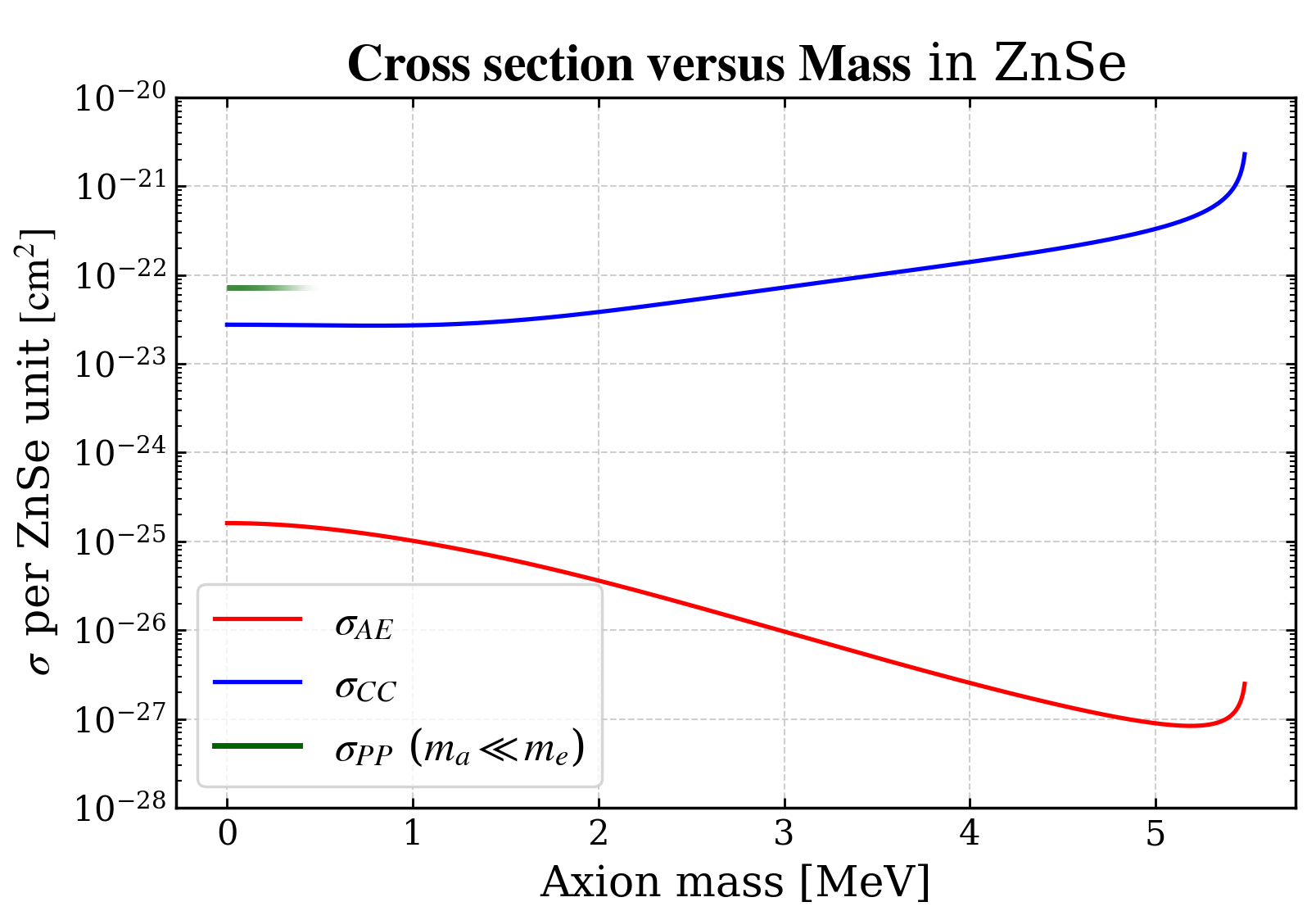}
\caption{Mass dependence at $E_a=5.493\,\mathrm{MeV}$.}
\label{fig:crossectionsmass}
\end{subfigure}
\caption{Cross sections (see App. \ref{app}) for axion interactions in ZnSe with $g_{ae} = 1$. The pair-production approximation in Eq.~\ref{eq} applies only for $m_a\ll m_e$. All cross sections are given per ZnSe formula unit ($\sigma_{AE}$ is the sum over Zn and Se, $\sigma_{CC}$ over 64 electrons).}
\label{fig:cross}
\end{figure}
\noindent\Cref{fig:cross} shows the cross sections for $g_{ae}=1$ as a function of energy at a fixed axion mass of $m_a=10^{-4}\,\mathrm{MeV}$ and their dependence on the mass at fixed energy $E_a=5.493\,\mathrm{MeV}$. The mass dependence determines the relative interaction probabilities used to construct the signal model. \\
The adopted cross sections use different target conventions: axioelectric absorption is expressed per atom, whereas Compton conversion is expressed per electron. For pair production, the photon interaction coefficient for ZnSe is taken from the XCOM database \cite{Berger1999XCOM}, which already accounts for both elements in the compound. These different normalizations are accounted for when computing the expected signal contributions.

\section{The CUPID-0 experiment}\label{sec:cupid0}
\begin{figure}[ht]
    \centering
    \includegraphics[width=0.6\linewidth]{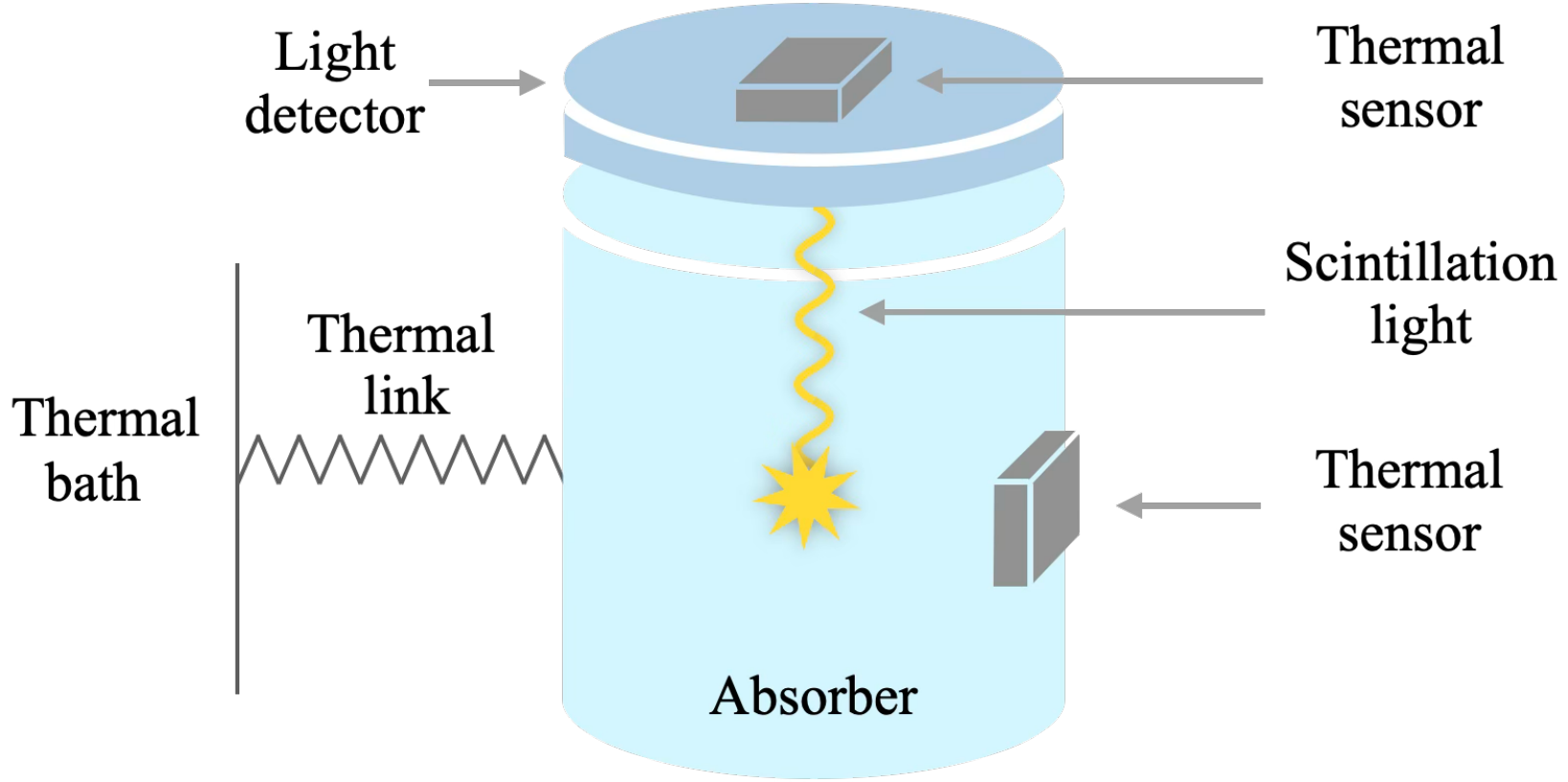}
    \captionsetup{width=0.98\linewidth}
    \caption{Schematic view of a scintillating cryogenic calorimeter, displaying the heat bath, thermal sensor and light detector.} 
    \label{fig:scintcryocalo}
\end{figure}

CUPID (CUORE Upgrade with Particle IDentification) \cite{CUPID:2025avs} is the next-generation upgrade of CUORE (Cryogenic Underground Observatory for Rare Events) \cite{science}, the largest array of cryogenic calorimeters ever operated, located at the Laboratori Nazionali del Gran Sasso (LNGS). The main goal of the CUORE and CUPID experiments is to search for neutrinoless double-beta decay (\bb). Situated beneath the Gran Sasso mountains, the LNGS benefit from natural cosmic ray shielding, reducing the muon flux by roughly six orders of magnitude compared to surface levels \cite{muonflux}.\\
The CUPID experiment employs crystals operated as scintillating cryogenic calorimeters to measure the energy deposited by incoming particles (\Cref{fig:scintcryocalo}). When energy is deposited within the crystal, it propagates through the lattice in the form of phonons, causing an increase in the temperature of the crystal.  In order for the detector to be sensitive to such a small temperature variation, of the order of 100 $\mu$K per MeV of deposited energy \cite{Brofferio_2018}, the crystals are kept at a very low temperature ($\sim10\,\mathrm{mK}$) by means of a dilution refrigerator. Due to the scintillating properties of the selected crystals, a portion of the deposited energy is converted into scintillation light, which can be measured together with the temperature variation. The simultaneous detection of heat and scintillation light allows for particle identification, discerning \alfa particles, which constitute the dominant background for \bb search of $^{130}$Te in CUORE \cite{datadriven}, from \bg particles. 

\noindent \cupido was the first CUPID demonstrator, composed of an array of 24 ZnSe crystals enriched to 95\% in $^{82}$Se \cite{DAFINEI2017158, Balabanov_2023}, a candidate isotope for \bb decay, for an overall mass of 9.65 kg. Each crystal was surrounded by a plastic reflective foil in order to enhance the light collection efficiency. 
All crystals are assembled into five closely packed 
towers using a copper mechanical structure with polytetrafluoroethylene (PTFE) clamps.\\  
The ZnSe crystals are alternated with light detectors (LDs), each consisting of a 
170\,$\mu$m thick Ge disk operated as a cryogenic calorimeter; each disk is coated with a 60$\,$nm SiO layer to enhance light collection efficiency \cite{Beeman_2013}. 
Both the ZnSe crystals and the LDs are instrumented with NTD (Neutron Transmutation Doped) Ge thermistors as thermal sensors.\\
The detector is surrounded by several shielding layers placed both inside and outside the cryostat, 
ensuring close to $4\pi$ coverage against ambient $\gamma$ radiation and neutrons. 
The innermost shield of the cryostat is mainly built from ancient lead, strongly depleted in $^{210}$Pb, recovered from a Roman shipwreck.\\

\noindent A second phase of the experiment was carried out after removing the plastic reflecting foil, as the large light output of ZnSe already ensured an
excellent particle identification capability. While in the first phase (Phase I), surface $\alpha$ events were largely absorbed by the reflecting foil, in the subsequent phase (Phase II) these could reach the neighbouring crystals, allowing a more effective topological reconstruction of this background.
Moreover, during Phase II, a muon veto based on plastic scintillators was operated, \cite{Pagnanini_2020}, and an additional
copper shield was installed at the 10\,mK stage, directly facing the detector~\cite{CUPID0_globalBkg2023}.

\section{Data Analysis}\label{sec:analysis}
This work uses 9.95~kg$\cdot$yr from Phase I and 5.74~kg$\cdot$yr from Phase II of ZnSe exposure and the same data processing \cite{Azzolini_2018} and selection, aimed at excluding non-particle and pile-up events, of Ref. \cite{cupidbkgmodel}, which led to an efficiency of (95.7 $\pm$ 0.5)\% for Phase I, and (94.8 $\pm$ 0.7)\% for Phase II \cite{CUPID0_globalBkg2023}, constant above 150 keV. In particular, in contrast to Ref. \cite{cupidT120}, we do not apply the cut to remove events from the $^{212}$Bi-$^{208}$Tl decay chain using a delayed-coincidence veto since it is expected to contribute negligibly to the background in the energy region of interest for this search, which would not justify the reduction in signal efficiency. 

\begin{figure}[htbp]
    \centering
    \begin{minipage}{0.49\linewidth}
        \centering
        \includegraphics[width=\linewidth]{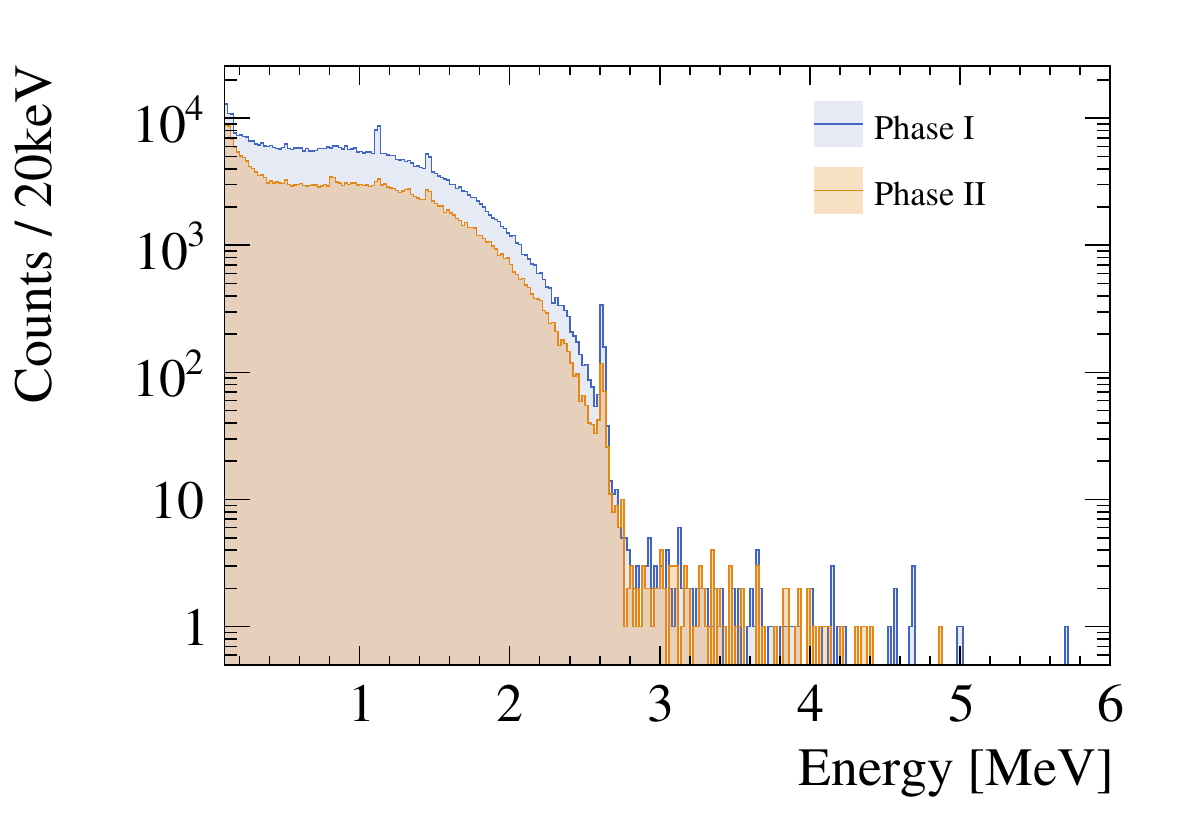}\\
        (a) $M1_{\beta/\gamma}$ energy spectrum.
    \end{minipage}\hfill
    \begin{minipage}{0.49\linewidth}
        \centering
        \includegraphics[width=\linewidth]{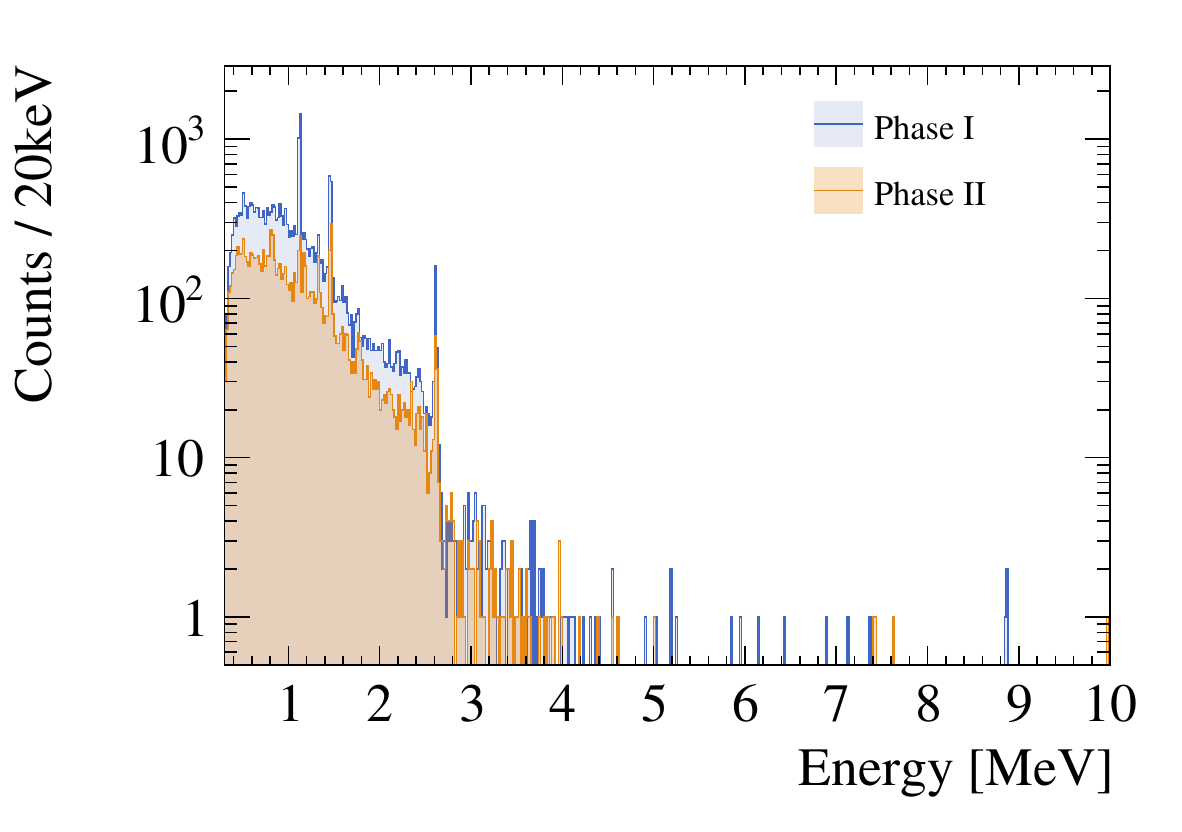}\\
        (b) \MM summed-energy spectrum.
    \end{minipage}
    \caption{Measured energy spectra after the analysis selections:
    (a) $M1_{\beta/\gamma}$ and (b) $M2_{\beta/\gamma}$.
    Phase~I data (9.95\,kg$\cdot$yr of Zn$^{82}$Se) are shown in blue
    and Phase~II data (5.74\,kg$\cdot$yr) in orange.}
    \label{fig:analysis_data}
\end{figure}

\noindent Events are classified according to their multiplicity and particle type. The multiplicity is the number of crystals 
recording coincident energy deposits within a 20\,ms window. Single-crystal events are divided into $\alpha$ and $\beta/\gamma$ using the pulse shape of the scintillation signal \cite{cupidT120}. In the following, $M1_{\beta/\gamma}$ and $M1_{\alpha}$ denote single-multiplicity $\beta/\gamma$ and $\alpha$ spectra, respectively, while \MM denotes the double-multiplicity spectrum of the summed energies deposited in the two crystals. In the latter, both members of a pair are required to satisfy the detector selection and to be classified as $\beta/\gamma$. To suppress spurious coincidences we also require  each energy deposit of the pair to exceed 150 keV. The requirement on the coincident event is relaxed to 100 keV if the main event's energy is above 3 MeV. The resulting single-multiplicity and double-multiplicity measured spectra are displayed in \Cref{fig:analysis_data}.\\
The axion interactions considered here produce electrons and photons that deposit energy in one or more neighbouring crystals, giving rise to characteristic structures in the $M1_{\beta/\gamma}$ and \MM spectra.

\begin{figure}[htbp]
    \centering

    \begin{minipage}{0.32\linewidth}
        \centering
        \includegraphics[width=0.9\linewidth]{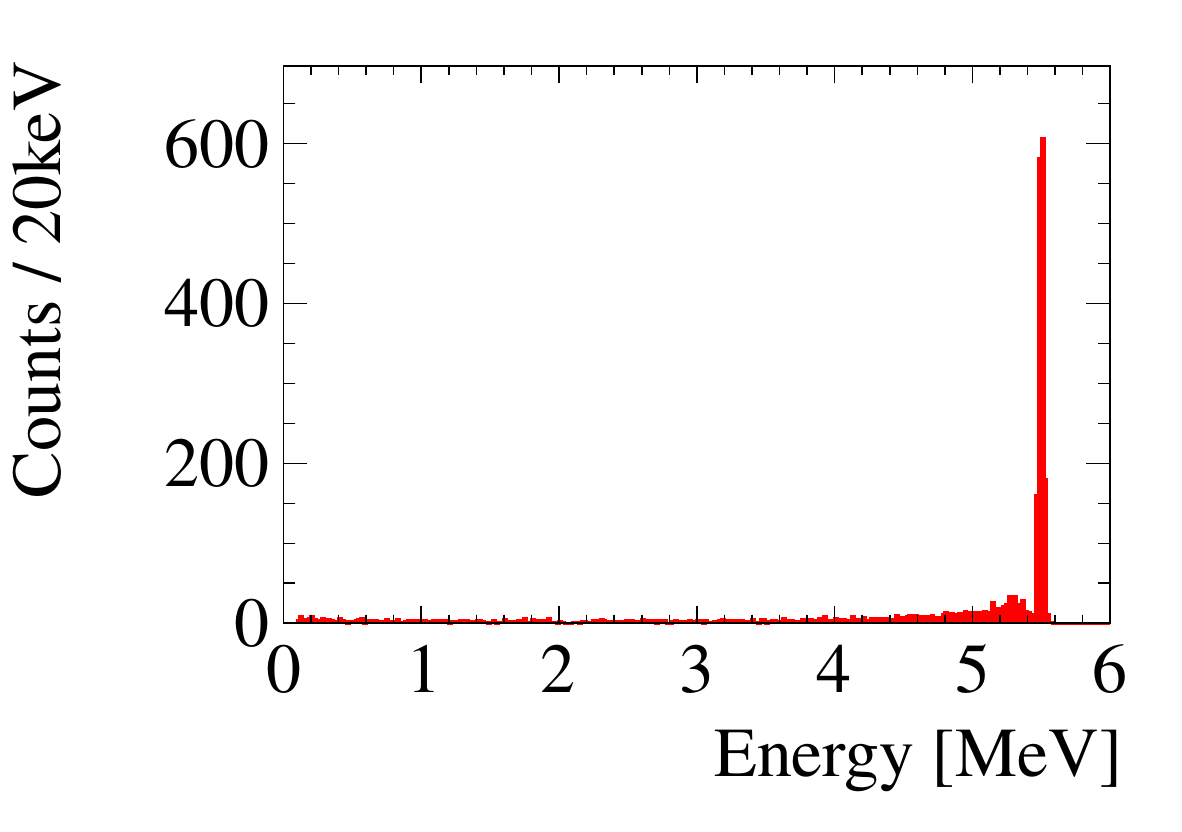}\\
        (a) Axioelectric effect
    \end{minipage}\hfill
    \begin{minipage}{0.32\linewidth}
        \centering
        \includegraphics[width=0.9\linewidth]{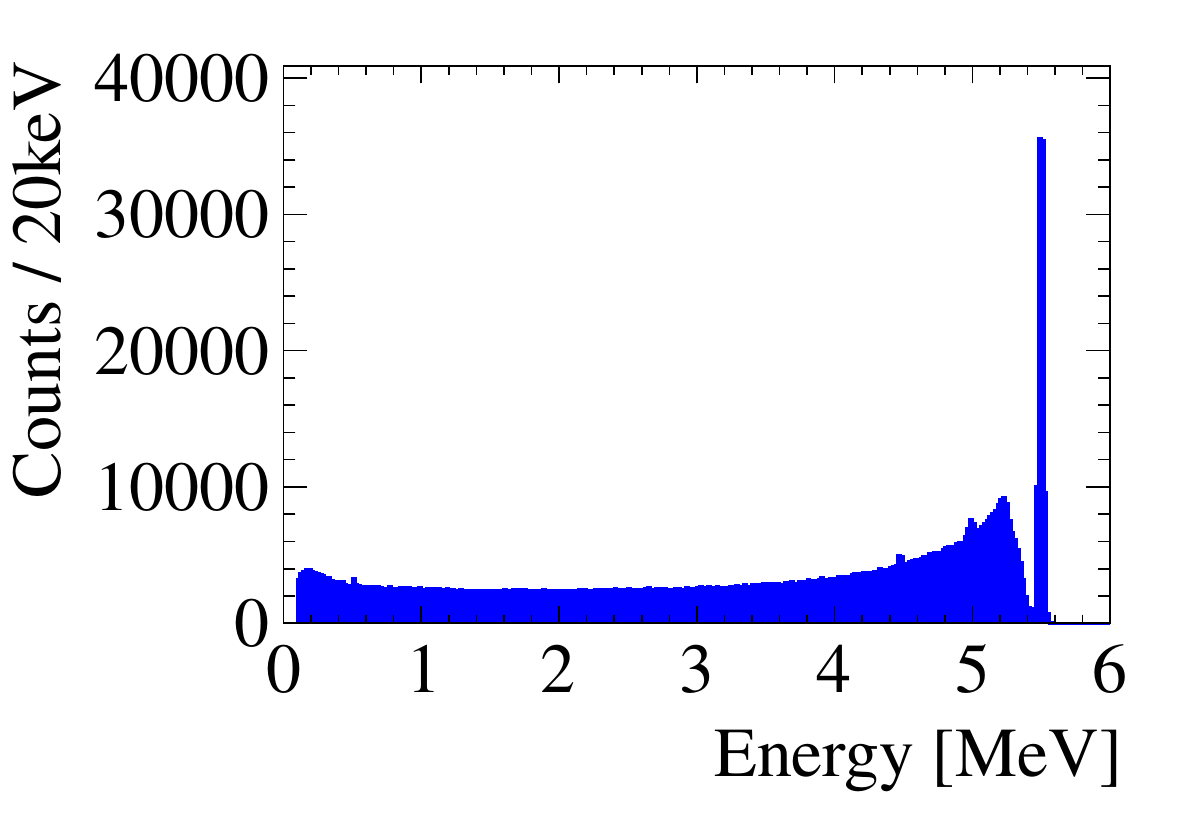}\\
        (b) Compton conversion
    \end{minipage}\hfill
    \begin{minipage}{0.32\linewidth}
        \centering
        \includegraphics[width=0.9\linewidth]{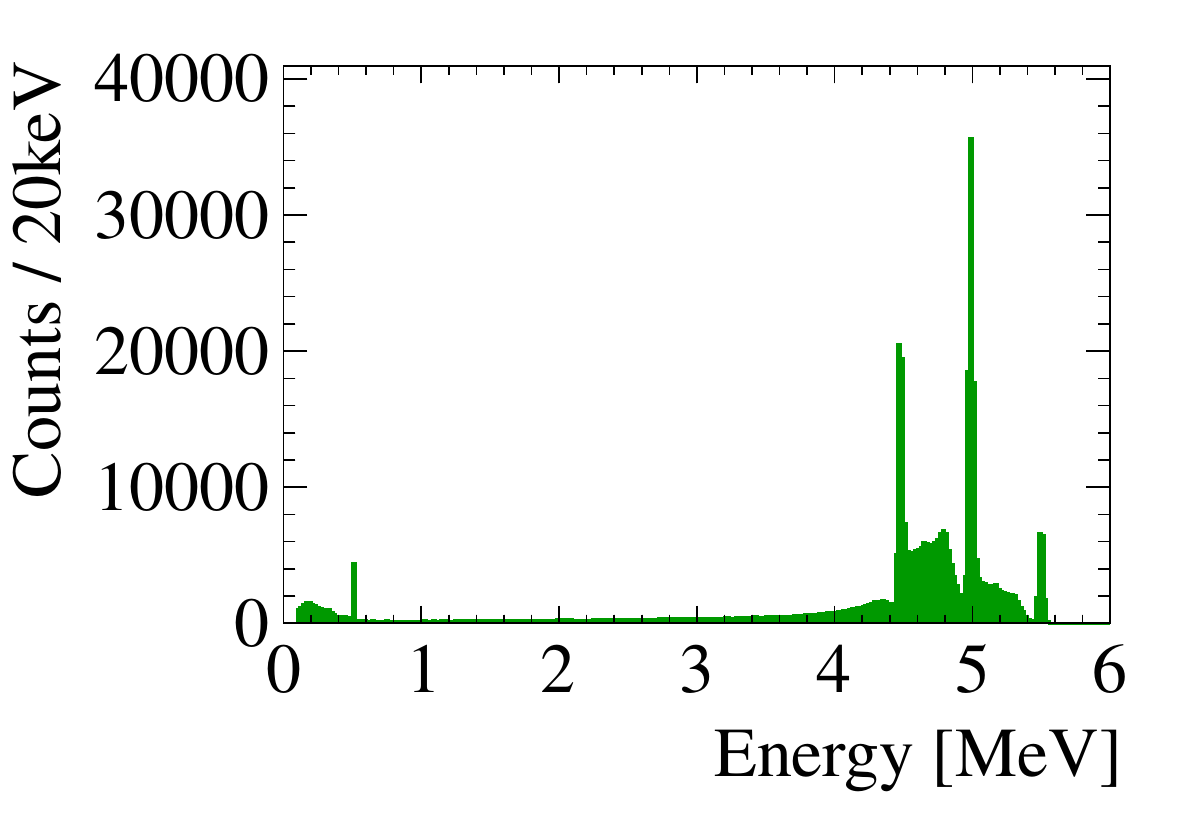}\\
        (c) Pair production
    \end{minipage}

    \caption{Simulated $M1_{\beta/\gamma}$ signal spectra for the three axion interaction processes.}
    \label{fig:signal_m1}

    \vspace{0.5cm}

    \begin{minipage}{0.32\linewidth}
        \centering
        \includegraphics[width=0.9\linewidth]{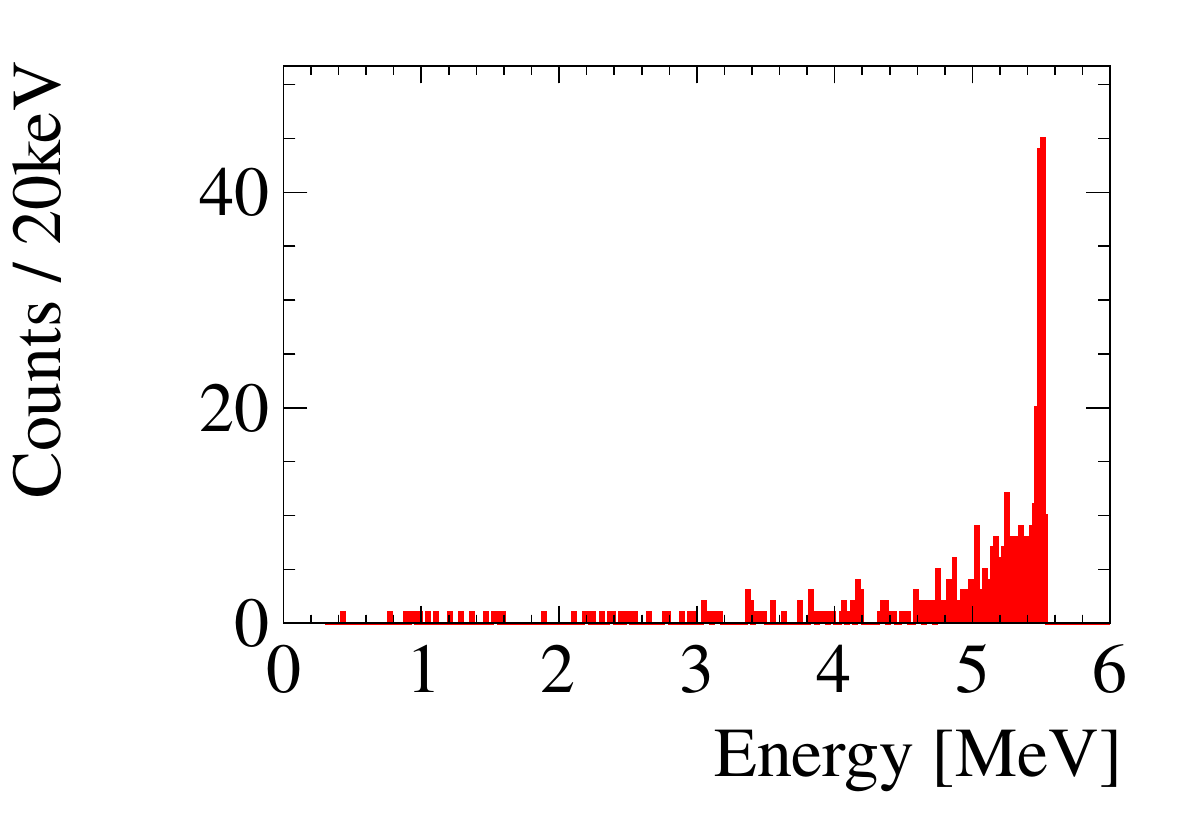}\\
        (a) Axioelectric effect
    \end{minipage}\hfill
    \begin{minipage}{0.32\linewidth}
        \centering
        \includegraphics[width=0.9\linewidth]{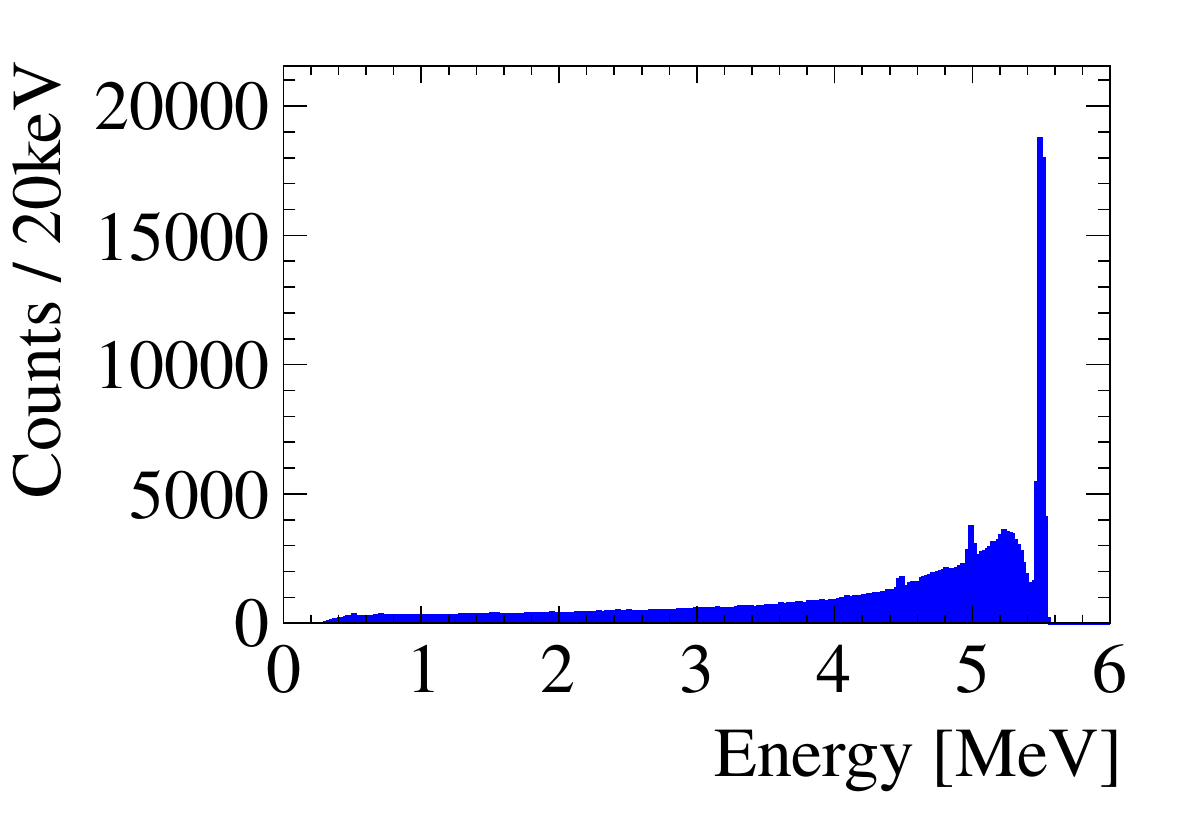}\\
        (b) Compton conversion
    \end{minipage}\hfill
    \begin{minipage}{0.32\linewidth}
        \centering
        \includegraphics[width=0.9\linewidth]{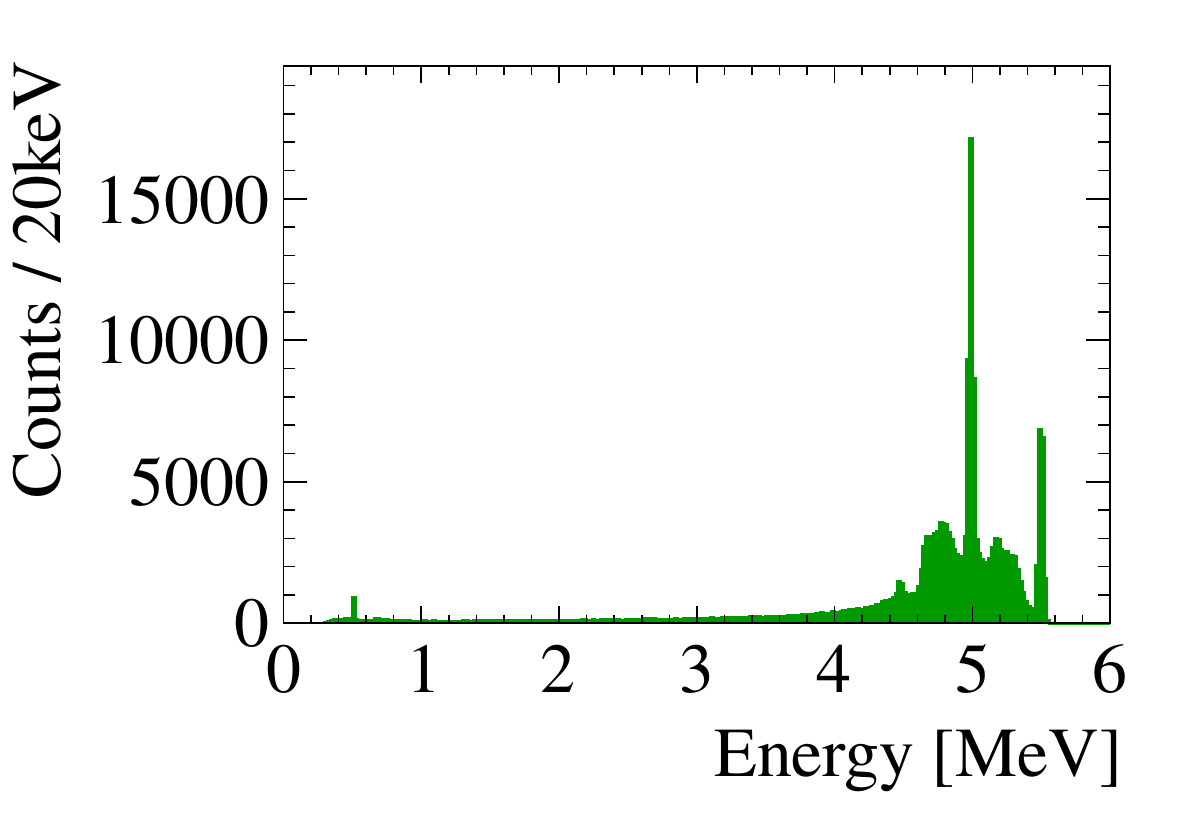}\\
        (c) Pair production
    \end{minipage}

    \caption{Simulated \MM signal spectra for the three axion interaction processes, requiring both energy deposits to be classified as $\beta/\gamma$.}
    \label{fig:signal_m2}
\end{figure}

\noindent The detector response to axioelectric absorption, Compton conversion and axion-induced pair production 
is obtained using photon-interaction Monte Carlo simulations. The simulated energy deposits are used to construct a template for each interaction in each of the two event categories. \\
Figures~\ref{fig:signal_m1} and~\ref{fig:signal_m2} show the three signal contributions separately for $M1_{\beta/\gamma}$ and \MM. The fraction of signal events with higher multiplicities is subdominant and not included in this analysis (2.4\% for the axioelectric effect, 6.9\% for the Compton effect, and 12.0\% for pair production). In the adopted signal model, the individual spectral shapes are independent of the axion mass; the mass dependence enters through the cross sections, which determine the relative weights of the three templates.\\
If the energy is completely contained within one crystal, a peak is produced at the axion energy, approximately 5.5\,MeV. Energy escaping the crystal gives rise to lower-energy structures and continua. For pair production, escape of one or both 511 keV annihilation photons produces single and double escape peaks, in addition to the full-energy peak. In coincident events, energy escaping one crystal can be recovered in a second crystal, contributing to the summed-energy spectrum. For instance, for a massless axion, the \MM category accounts for $\sim$29\% of the total expected signal. Including this spectrum therefore recovers a significant fraction of the signal that would be lost in a single-crystal analysis. As a reference, the containment efficiencies for the three signatures in CUPID-0, including both $M1_{\beta/\gamma}$ and \MM with a 100 keV threshold,  are $\sim$0.71, $\sim$0.57 and $\sim$0.45 for axioelectric, Compton conversion and axion-induced pair production, respectively.

\noindent The region of interest is chosen by comparing the simulated signal with the background predicted by the CUPID-0 background model \cite{cupidbkgmodel}.
The upper boundary is fixed at 5580 keV, above which the adopted signal templates contain no events. A dedicated study was performed to determine the lower boundary of the fit region, $E_{\mathrm{left}}$. For each candidate interval, the signal and background were integrated over both fitted spectra, and the figure of merit

\begin{equation}
Q(E_{\mathrm{left}})=
\frac{
N^{a}_{M1_{\beta/\gamma}}
+
N^{a}_{M2_{\beta/\gamma}}
}{
N^{\mathrm{BKG}}_{M1_{\beta/\gamma}}
+
N^{\mathrm{BKG}}_{M2_{\beta/\gamma}}
}
\,\Delta E,
\qquad
\Delta E=5580\,\mathrm{keV}-E_{\mathrm{left}},
\label{eq:Q}
\end{equation}
was evaluated. Here, $N^{a}_{s}$ and $N^{\mathrm{BKG}}_s$ denote the
simulated axion signal and expected background counts respectively,
integrated over the candidate interval in spectrum $s$. Multiplication by $\Delta E$, for a locally flat background, compensates for the automatic increase in the signal-to-background ratio that would arise from narrowing the interval while retaining the same signal.
 The background normalization is taken from the background model. The signal components are weighted according to their expected contributions at $m_a=0$, preserving their relative populations in the two fitted multiplicity spectra. 
\\
The quantity increases as the lower boundary is raised towards approximately 4600 keV, which is therefore chosen as the first threshold. Alternative threshold choices are tested as systematics, which will be described in the following section. 
In the chosen ROI, the background model identifies muons as the main contribution, whose template is the only component, together with the axion signal, in the fit. The operation of the muon veto is expected to reduce the background in the ROI, so the two phases of the experiment are fitted separately, to be combined at a later stage of the analysis.
The contribution of the crystals’ bulk $^{232}$Th contamination, potentially relevant to the Phase II background depending on the muon veto efficiency, is assessed as a systematic effect by adding a dedicated spectral component to the fit model, as described in Section \ref{sec:results}.


\noindent The $M1_{\beta/\gamma}$ and \MM spectra are fitted simultaneously
with a Bayesian model. At each fixed axion mass, the relative
contributions of the included interaction processes are determined
by their cross sections. A single signal normalization parameter, $S$, represents the expected number of axioelectric interactions (chosen as the reference process), while the other signal signatures are scaled accordingly so that the total expected number of axion interactions is
$
S_{\mathrm{tot}} =
S\left[1+R_{\mathrm{CC}}(m_a)+R_{\mathrm{PP}}(m_a)\right],
$ where $R_{\mathrm{CC}}$ and $R_{\mathrm{PP}}$ are the ratios
of the Compton-conversion and pair-production cross sections
to the axioelectric cross section, respectively, with all cross
sections expressed per ZnSe unit. 
A second parameter, $B_{\mu}$, sets the muon normalization.
Both parameters are shared between the two spectra, whose relative
populations are determined by the simulations. \\
With $s$ labeling the spectrum and $i$ the energy bin, the expected number of events is written as
\begin{equation}
    \lambda_{s,i}(\boldsymbol{\theta};m_a)
    =S\,N^a_{s,i}(m_a)+B_{\mu}\,N^{\mu}_{s,i},
    \qquad \boldsymbol{\theta}=(S,B_{\mu}),
    \label{eq:expected_counts}
\end{equation}
where $N^a_{s,i}(m_a)$ is the expected signal bin population
per axioelectric interaction, including the associated Compton
and, where applicable, pair-production contributions with their
cross section weights. The simulated detector response accounts
for the fraction of each contribution entering spectrum $s$ and
energy bin $i$, so that $S$ refers to the total number of axioelectric interactions rather than only those retained in
the ROI. The count $N^{\mu}_{s,i}$ represents the corresponding bin population for the muon spectra.\\
For observed bin counts $n_{s,i}$, the Poisson data likelihood is
\begin{equation}
    \mathcal{L}(D,\boldsymbol{\theta})=
    \prod_s\prod_i
    \frac{\lambda_{s,i}(\boldsymbol{\theta})^{n_{s,i}}
    e^{-\lambda_{s,i}(\boldsymbol{\theta})}}{n_{s,i}!}
    =\mathcal{L}_{M1_{\beta/\gamma}}(D,\boldsymbol{\theta})
    \mathcal{L}_{M2_{\beta/\gamma}}(D,\boldsymbol{\theta}),
    \label{eq:analysis_likelihood}
\end{equation}
where $D$ denotes the measured data and the mass dependence is left implicit.\\
Uniform priors are assigned to the non-negative signal and muon normalizations. 
The posterior distribution is sampled using the Bayesian Analysis Toolkit (BAT) \cite{BAT} with a Metropolis-Hastings Markov Chain Monte Carlo algorithm. The signal posterior is obtained by marginalizing over $B_{\mu}$. The procedure is repeated for the threshold and binning fit configurations and for the axion masses considered, updating the relative weights of the three signal contributions according to the chosen mass. The resulting signal posteriors and their combination using the Bayesian evidences are presented in the following section.

\section{Results and Systematics}\label{sec:results}
\begin{figure*}[t]
    \centering
    \begin{subfigure}{\textwidth}
        \centering
        \includegraphics[width=0.49\textwidth]{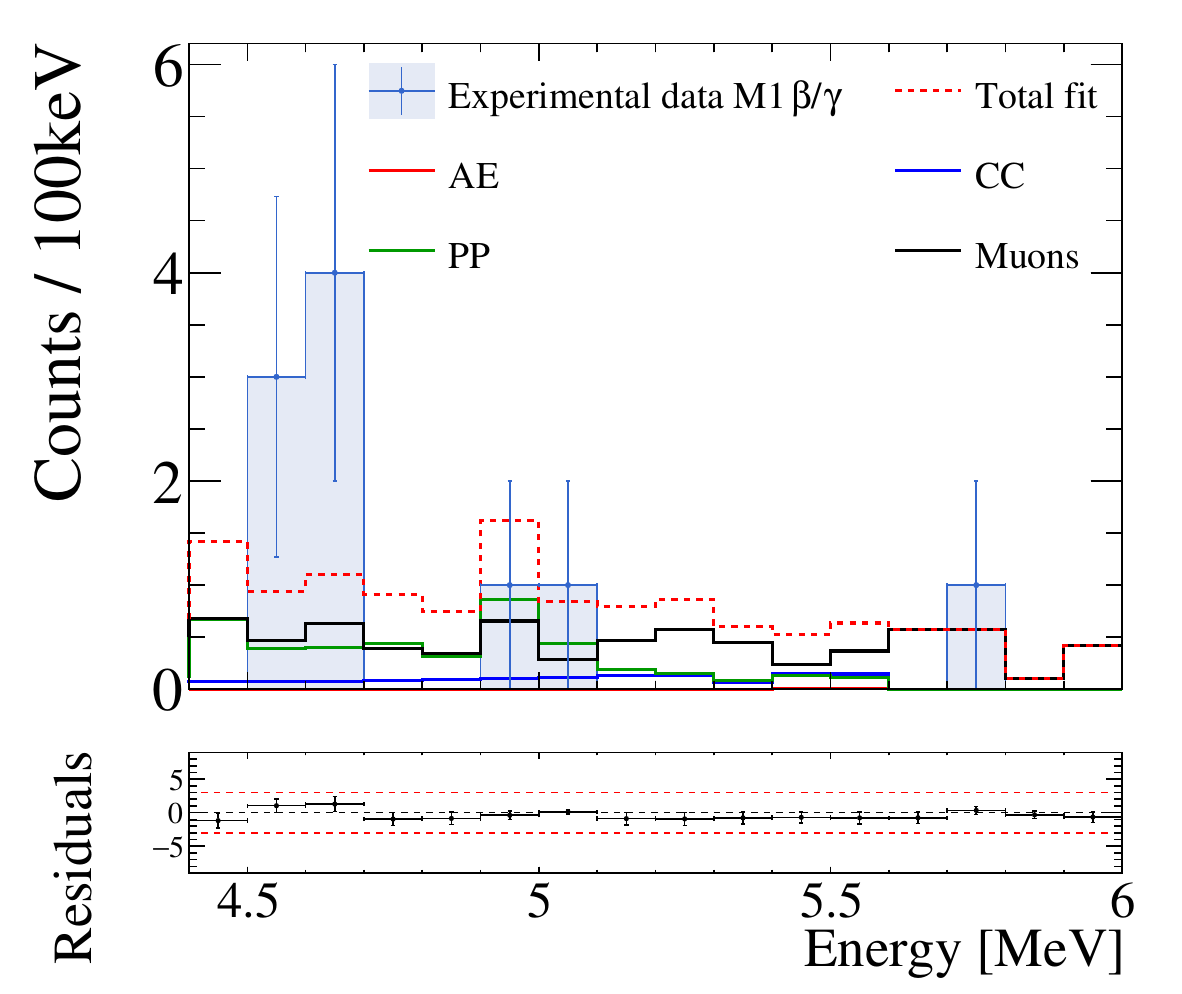}
        \hfill
        \includegraphics[width=0.49\textwidth]{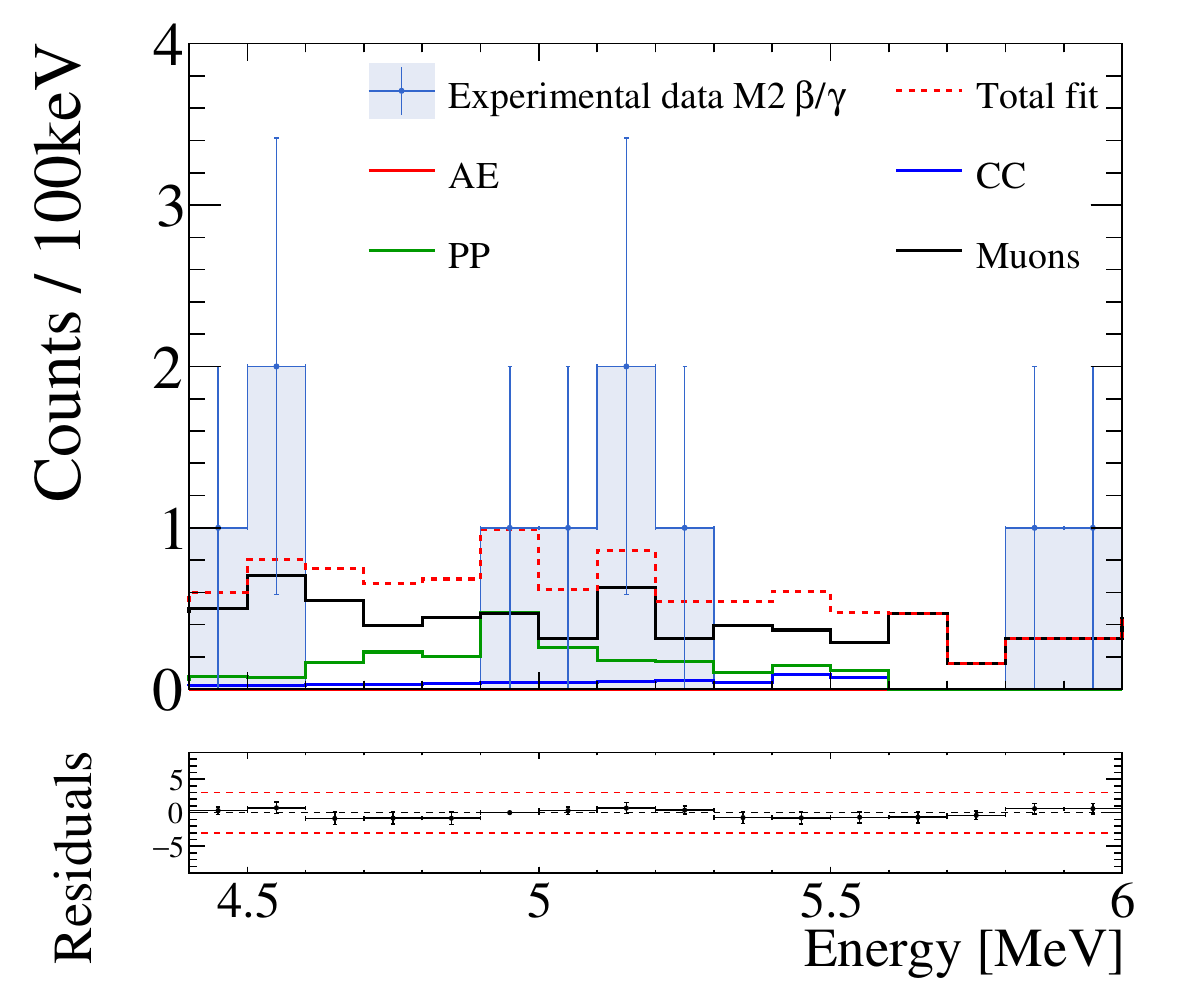}
        \caption{Phase I}
    \end{subfigure}
    \begin{subfigure}{\textwidth}
        \centering
        \includegraphics[width=0.49\textwidth]{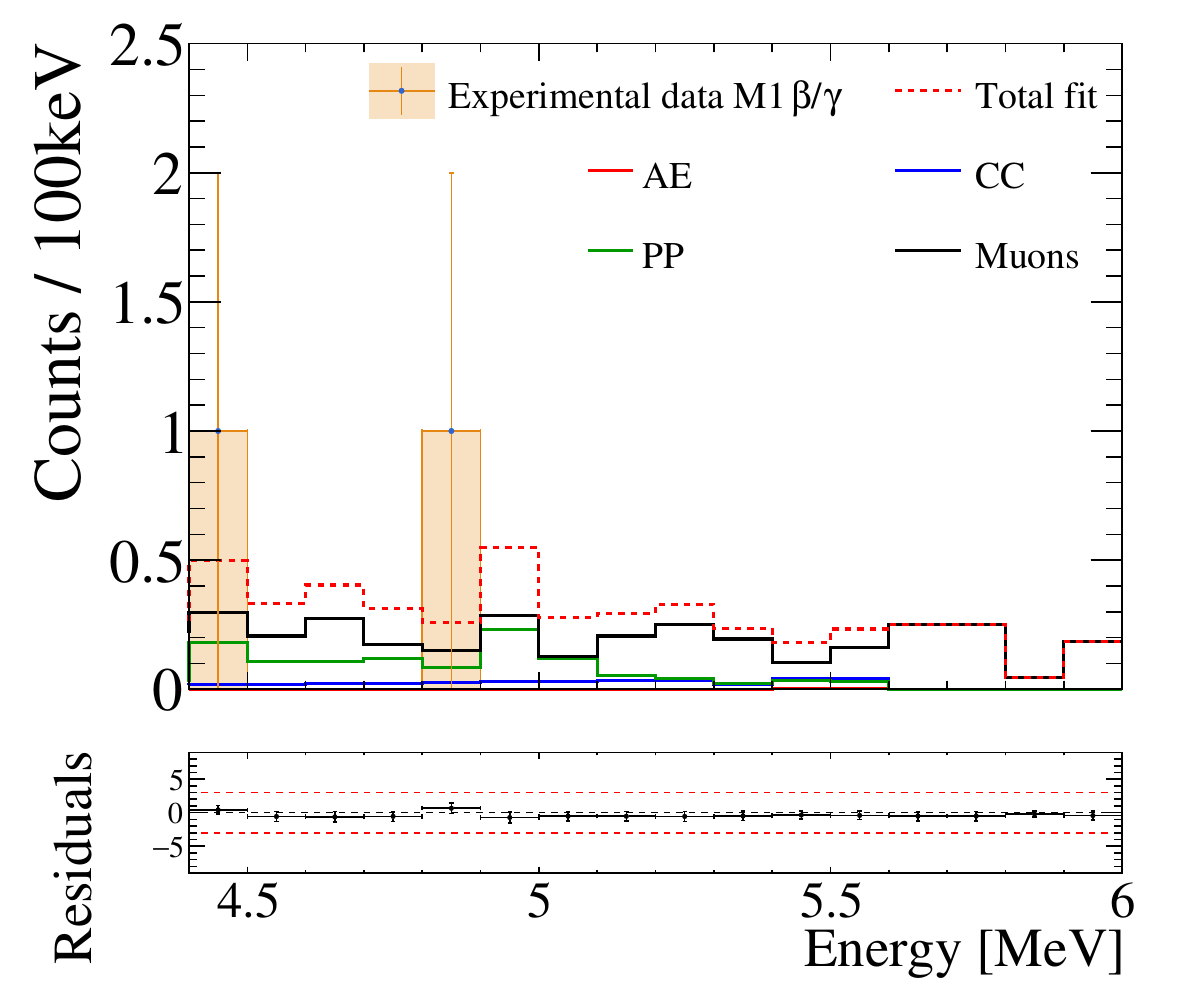}
        \hfill
        \includegraphics[width=0.49\textwidth]{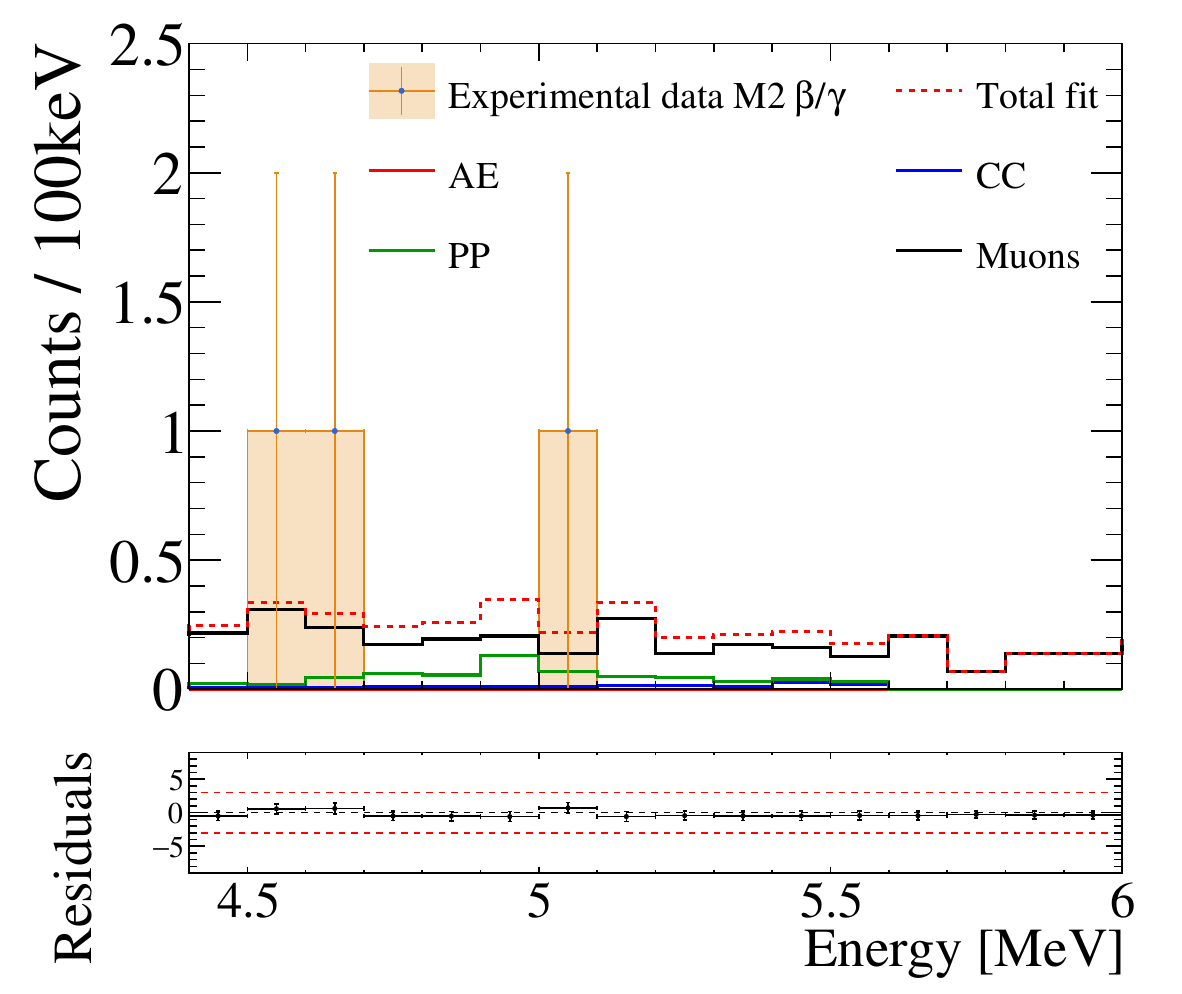}
        \caption{Phase II}
    \end{subfigure}
    \caption{
        Measured $M1_{\beta/\gamma}$ (left) and \MM (right) spectra of Phase I (top) and Phase II (bottom)
        for a lower energy boundary of 4440\,keV and a bin width of 100\,keV. 
        The data are shown in light blue (Phase I) and orange (Phase II) and the total fitted model (evaluated at the posterior mean values of the fit parameters)
        is shown as a dashed red line.
        The individual axioelectric, Compton conversion, and pair-production
        contributions are shown as solid red, blue, and green lines, respectively;
        the muon contribution is shown in black.
        The lower panels show the normalized residuals,
        $r_i=(n_i-\mu_i)/\sqrt{n_i+\mu_i+V_i}$,
        where $n_i$ and $\mu_i$ are the observed and predicted counts in bin $i$,
        respectively, and $V_i$ is the model variance calculated from the
        parameter covariance matrix.
    }
    \label{fig:fit4440bin100}
\end{figure*}

\begin{figure}[htb]
    \centering
    \includegraphics[width=0.8\linewidth]{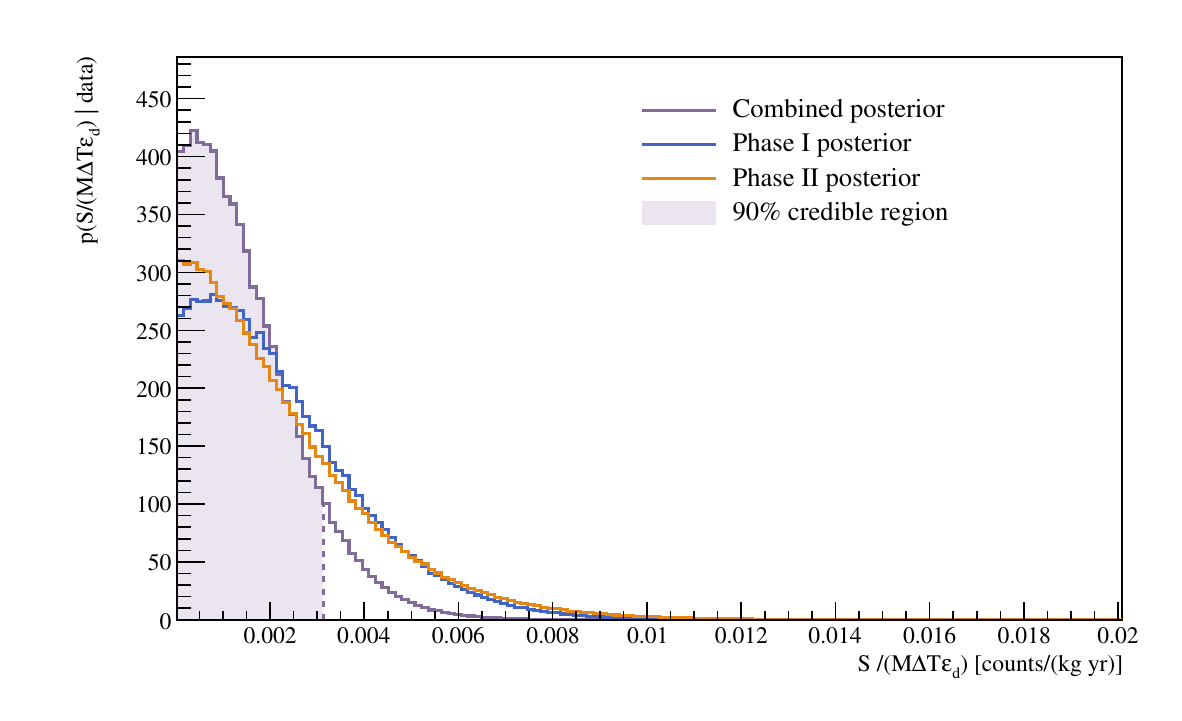}
    \caption{Evidence-weighted posterior distribution, Phase I (blue), Phase II (orange), and combined (purple) for the efficiency-weighted rate of axioelectric interactions, $S/(M\Delta T \varepsilon_d) $, at $m_a=0$, including in the model axioelectric absorption, Compton conversion and axion-induced pair production. The shaded region contains 90\% of the combined posterior probability, leading to the limit of Eq. \ref{eq:ultrafinal_coupling_limit}.}
    \label{fig:signalposterior}
\end{figure}

The simultaneous fit of the $M1_{\beta/\gamma}$ and \MM spectra results in a posterior distribution on $S$, after marginalization over the background fit parameter. We first consider $m_a=0$, including all three interaction processes: axioelectric absorption, Compton conversion and axion-induced pair production.
Once the axion mass value is fixed, a combination of binning and threshold is chosen to perform the fit. \\The chosen ROI has a lower energy threshold of 4600 keV, as previously described in \Cref{sec:analysis}; as alternative choices to evaluate systematic uncertainties, we performed the analysis using 4440 and 5100 keV as thresholds. In particular, the first includes all the characteristic structures from the signal spectra, including the double escape peak of the pair-production signature, while the second restricts the fit mainly to the full-energy peak region.
Three choices of bin widths of 20, 100 and 200 keV are also tested for each threshold. Finally, we added to the model a background component describing bulk $^{232}$Th contamination of the crystals, whose spectrum extends up to 5 MeV. 
This component was found to be compatible with 0 within 2.0 $\sigma$ and 1.4 $\sigma$ in Phases I and II, respectively.\\
In all the configurations the reconstructed muon background during Phase I is found to be compatible within 1.5$\sigma$ with the expected flux \cite{cupidbkgmodel}. From Phase II data, we estimate a muon-veto efficiency of $\sim$56\% in the ROI, assuming that all events are due to muons.
The measured spectra and the corresponding fitted model for both phases, including the background contribution, are shown in \Cref{fig:fit4440bin100} for a lower energy boundary of 4440\,keV and a bin width of 100\,keV.
To combine the results, each configuration is treated as an alternative model $M_i$. 
Equal prior probabilities are assigned to the ten models. Applying the law of total probability, the combined signal posterior is obtained as a weighted average of the individual posteriors, with each weight given by the corresponding model's Bayesian evidence, as described in Ref. \cite{sterili}.\\
The posteriors obtained, shown in \Cref{fig:signalposterior}, display no evidence of a signal; we therefore set a 90\% credible upper limit by integrating the posterior up to 90\% probability content.
The limit on $S$ is converted into an upper limit on the product of axion-to-nucleon and axion-to-electron couplings, according to the procedure described in Appendix~\ref{app:coupling_conversion}:

\begin{equation}
\begin{aligned}
    \left|g_{ae}g_{aN}^{(3)}\right|
    &< 7.9\times10^{-11}
    && (90\%~\mathrm{credible~interval},\ m_a=0,\ \mathrm{Phase~I})\\
    \left|g_{ae}g_{aN}^{(3)}\right|
    &< 8.2\times10^{-11}
    && (90\%~\mathrm{credible~interval},\ m_a=0,\ \mathrm{Phase~II})
\end{aligned}
\label{eq:combined_coupling_limit}
\end{equation}
\\
Among all configurations, the strongest upper limits are $7.9\times10^{-11}$ (4600 keV threshold, 200 keV binning) and $7.5\times10^{-11}$ (4440 keV threshold, 100 keV binning, including $^{232}$Th), for Phase I and II, respectively. Similarly, the weakest limits are $11\times10^{-11}$ (5100 keV threshold, 20 keV binning) and $10\times10^{-11}$ (5100 keV, similar for all binnings), for Phase I and II, respectively.\\
The limit achieved from Phase II is similar to Phase I, despite a $\sim$1.7 times smaller exposure, thanks to the suppression of the muon background. The posteriors achieved on the signal rate for Phase I and Phase II can be combined. Since we employed a flat prior on the signal parameter, this corresponds to multiplying the posteriors. This results in a combined limit of:
\begin{equation}
\begin{aligned}
    \left|g_{ae}g_{aN}^{(3)}\right|
    &< 6.5\times10^{-11}
    && (90\%~\mathrm{credible~interval},\ m_a=0,\ \mathrm{Combined})
\end{aligned}
\label{eq:ultrafinal_coupling_limit}
\end{equation}

\begin{figure}[ht]
    \centering
    \includegraphics[width=0.75\linewidth]{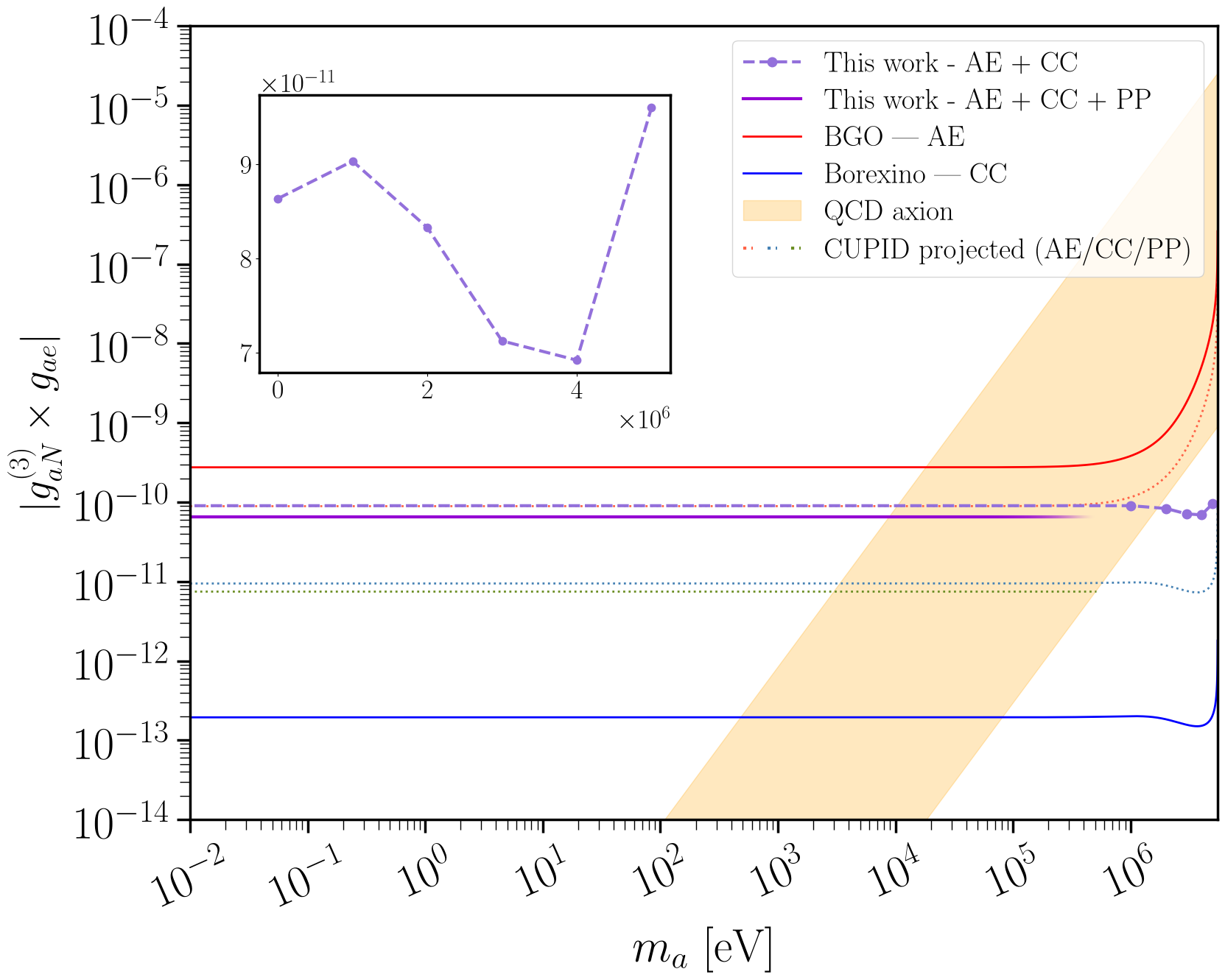}
    \caption{The exclusion curve obtained from 90\% credible upper limits on $\left|g_{ae}g_{aN}^{(3)}\right|$ as a function of the axion mass, considering both axioelectric (AE) absorption and Compton conversion (CC) is shown as a light purple dashed line with markers. The result for $m_a\ll m_e$, taking into account all three interaction processes (AE+CC+PP), is displayed with a purple line. The results achieved with BGO cryogenic calorimeters (AE) and Borexino (CC) are shown in red and blue lines, respectively. The projections for the CUPID experiment are shown as dotted lines (AE in red, CC in blue and PP in green). The yellow band represents the allowed parameter space for the axion to solve the strong CP problem, according to KSVZ and DFSZ models (namely $g_{aN}^{(3)} = (g_{an}-g_{ap})/2$, with $g_{an}(m_a)$ and $g_{ap}(m_a)$ from Ref. \cite{cajohare}). }
    \label{fig:mass_exclusion}
\end{figure}

\noindent The mass dependence of the constraint is evaluated by repeating the analysis for axion masses of 0, 1, 2, 3, 4 and 5\,MeV. As discussed in \Cref{sec:axions}, the pair-production cross section is valid only for $m_a\ll m_e$. Moreover, below $m_e$ all three cross sections are nearly flat, so we do not perform a finer mass scan in this region. Therefore, all the fits performed with test masses higher than 0 include only axioelectric absorption and Compton conversion. \\
At each mass, the relative contributions of the two processes are updated using the cross sections shown in \Cref{fig:crossectionsmass}. In each case, the fit uses a lower energy boundary of 4440 keV and a bin width of 100 keV. As described before, for each mass we combined the posteriors from the two phases.
The resulting 90\% credible upper limits are shown in \Cref{fig:mass_exclusion} in the $\left|g_{ae}g_{aN}^{(3)}\right|$ versus $m_a$ plane.

\newpage
\section{Conclusions}
\color{black}Previous searches for the same solar axion line were performed with BGO scintillation detectors, BGO scintillating bolometers, and by the Borexino experiment ~\cite{Derbin_2010, BGO, Borexino2013, Borexino2025}. 
Large liquid scintillators like Borexino could profit from the large fiducial volume, containing 145 tons of pseudocumene, to achieve nearly complete containment of the deposited energy in the considered interactions. 
On the other hand, BGO-based experiments exploit the presence of bismuth, a heavy element, which makes the axioelectric process the most likely. Since the signal is mainly carried by electrons, the sensitivity of these experiments, despite their smaller scale compared to CUPID-0, is enhanced by better signal containment. The ZnSe crystals used in CUPID-0, designed to search for \bb of $^{82}$Se, contain elements heavier than those in Borexino’s scintillator but lighter than bismuth in BGO. This makes Compton conversion more relevant than the axioelectric interaction. 
Moreover, the recently investigated axion-induced pair production mechanism \cite{axioninducedpairproduction, feng2026probing549mevsolar} is the dominant interaction among the three processes considered in the low-mass regime. For this purpose, we implemented a novel technique to account for the three processes simultaneously.  \\The technology of CUPID-0 benefits from a complete rejection of $\alpha$-particle induced backgrounds and a $<$1\% energy resolution \cite{Petrillo:2026xiv} in the ROI, namely [4.44,5.58] MeV, leading to a $\sim 3 \times 10^{-4}$ counts/(keV kg yr) background level of single-site events with the operation of a muon veto. The segmented structure is exploited in the data analysis to reconstruct energy deposits shared between two crystals, improving the signal containment efficiency.\\
Following a Bayesian approach, we found no evidence of an axion interaction signal and we set a 90\% credible interval upper limit on the axion-to-nucleon times axion-to-electron coupling constant of 6.5 $\times$ 10$^{-11}$ for a massless axion. We extended this result up to a 5 MeV mass combining axioelectric effect and Compton conversion, since the axion-induced pair production cross section is estimated only for $m_a\ll m_e$, as shown in Fig. \ref{fig:mass_exclusion}.
The result provides the strongest constraint on pp-chain solar axions achieved with solid-state detectors.\\ 
Finally, we estimated the sensitivity (see App. \ref{appsens}) to this process of the next-generation experiment CUPID \cite{CUPID:2025avs}, which will operate an array of 1596 Li$_2$$^{100}$MoO$_4$ crystals to search for \bb of $^{100}$Mo with the same particle identification technique developed with CUPID-0. In particular, we conservatively assumed the background level expected at $\sim$ 3 MeV ($\sim$1 $\times$ 10$^{-4}$ counts/(keV kg yr)), the total Li$_2$$^{100}$MoO$_4$ foreseen exposure ($\sim$4.5 ton yr), and the same ROI and efficiency as CUPID-0. \\
This result extends the physics reach of CUPID-0 and quantifies the contribution of next-generation large-mass scintillating cryogenic calorimeters to the search for axions and ALPs over a broad mass range. 

\acknowledgments
This work was partially supported by the European Research Council (FP7/2007-2013) under Low--background Underground Cryogenic Installation For Elusive Rates (LUCIFER) Contract No. 247115 and by the Italian Ministry of University and Research (MIUR) through the grant PRIN a Scorrimento no. 202273P73A. We are particularly grateful to M. Iannone for the help in all the stages of the detector construction, A. Pelosi for the construction of the assembly line, M. Guetti for the assistance in the cryogenic operations, R. Gaigher for the calibration system mechanics, M. Lindozzi for the development of cryostat monitoring system, M. Perego for his invaluable help, the mechanical workshop of LNGS (E. Tatananni, A. Rotilio, A. Corsi, and B. Romualdi) for the continuous help in the overall setup design. We acknowledge the Dark Side Collaboration for the use of the low-radon clean room. This work makes use of the DIANA data analysis and APOLLO data acquisition software which has been developed by the CUORICINO, CUORE, LUCIFER, and CUPID-0 Collaborations. This work utilizes the ARBY software for GEANT4-based Monte Carlo simulations, which has been developed in the framework of the Milano-Bicocca R\&D activities and that is maintained by O. Cremonesi and S. Pozzi. The authors warmly thank F. Arias-Aragón, M. Giannotti, G. Grilli di Cortona, and F. Mescia, authors of Ref.~\cite{axioninducedpairproduction}, and A. V. Derbin, coauthor of Ref.~\cite{BGO}, for their valuable discussions and guidance on axion interaction cross sections.

\bibliographystyle{JHEP}
\bibliography{biblio}

\appendix
\section{Axion Interaction Cross Sections}\label{app}
This appendix reports the axioelectric, Compton conversion, and axion-induced pair production cross sections used to describe axion detection. The axion energy, mass, and momentum are denoted by $E_a$, $m_a$, and $p_a=\sqrt{E_a^2-m_a^2}$, respectively; $m_e$ is the electron mass and $\alpha$ is the fine-structure constant.

\subsection*{A.1 Axioelectric absorption}
\begin{equation}
a + e^- + Ze \rightarrow e^- + Ze
\end{equation}
For absorption by K-shell electrons, the high-energy expression reported in Ref. \cite{BGO}, valid under the assumption $E_a\gg E_b$, is
\begin{equation}
\begin{aligned}
\sigma_{AE}
&=
2\left(Z\alpha m_e\right)^5
\frac{g_{ae}^2}{m_e^2}
\frac{p_e}{p_a}
\Bigg[
\frac{4E_a\left(E_a^2+m_a^2\right)}
{\left(p_a^2-p_e^2\right)^4}
-
\frac{2E_a}
{\left(p_a^2-p_e^2\right)^3}
-
\frac{64}{3}
p_e^2 p_a^2 m_e
\frac{m_a^2}
{\left(p_a^2-p_e^2\right)^6}
\\
&\qquad
-
\frac{16m_a^2p_a^2E_e}
{\left(p_a^2-p_e^2\right)^5}
-
\frac{E_a}{p_e p_a}
\frac{1}{\left(p_a^2-p_e^2\right)^2}
\ln\left|
\frac{p_e+p_a}{p_e-p_a}
\right|
\Bigg].
\end{aligned}
\label{eq:axioelectric_cross_section}
\end{equation}
Here, $Z$ is the atomic number and $E_b$ is the electron binding energy. Neglecting nuclear recoil, the emitted electron has kinetic energy $T_e=E_a-E_b$, total energy $E_e=m_e+T_e$, and momentum $p_e=\sqrt{E_e^2-m_e^2}$.\\
Equation~\ref{eq:axioelectric_cross_section} describes the K-shell contribution. Ref.~\cite{BGO} estimates the contribution from the remaining shells by multiplying this expression by $5/4$. The resulting cross section is defined per atom. For ZnSe, the contributions from Zn and Se are summed to obtain the cross section per formula unit.

\subsection*{A.2 Compton conversion}
\begin{equation}
a+e^-\rightarrow\gamma+e^-
\end{equation}
For an electron initially at rest, the total cross section for $a+e^-\rightarrow\gamma+e^-$ is~\cite{axioninducedpairproduction}
\begin{equation}
\begin{aligned}
\sigma_{CC}
&=
\frac{g_{ae}^2\alpha}{8m_e^2p_a}
\Bigg[
\frac{2m_e^2(m_e+E_a)y}
{(m_e^2+y)^2}
+
\frac{4m_e(m_a^4+2m_a^2m_e^2-4m_e^2E_a^2)}
{y(m_e^2+y)}
\\
&\qquad
+
\frac{4m_e^2p_a^2+m_a^4}
{p_a y}
\ln\left|
\frac{m_e+E_a+p_a}
{m_e+E_a-p_a}
\right|
\Bigg],
\end{aligned}
\label{eq:inverse_compton_cross_section}
\end{equation}
where $y=2m_eE_a+m_a^2$. This expression gives the cross section per electron; atomic binding is neglected in this channel. The cross section is expressed per single electron. The corresponding cross section per ZnSe unit is obtained by multiplying by $Z_{\mathrm{Zn}}+Z_{\mathrm{Se}}=64$, the number of electrons per formula unit.

\subsection*{A.3 Axion-induced Pair Production}
\begin{equation}
a+{}^A_ZX\rightarrow{}^A_ZX+e^++e^-
\end{equation}
In the limit $m_a\ll m_e$, the cross section for axion-induced pair production in the electric field of a nucleus can be approximated as \cite{axioninducedpairproduction}
\begin{equation}
    \sigma_{PP}(E_a)
    \simeq
    2.6\,\frac{g_{ae}^2}{4\pi\alpha}\,
    \sigma_{\gamma ee}(E_a),
    \label{eq:pair_production_cross_section}
\end{equation}
where $\sigma_{\gamma ee}$ is the cross section for photon-induced pair production in the nuclear electric field, evaluated at the same incident energy. This relation applies only in the low-mass regime and does not describe the cross section dependence on $m_a$ outside this limit. Accordingly, pair production is included only in the low-mass result.\\
For ZnSe, the photon pair-production coefficient is taken from the XCOM database \cite{Berger1999XCOM} and already accounts for both elements in the compound. Multiplication by $A_{\mathrm{ZnSe}}/N_A$ converts this coefficient from a specific cross section (in $\mathrm{cm^2/g}$) to a cross section (in $\mathrm{cm^2}$) per ZnSe unit, where $A_{\mathrm{ZnSe}}$ is the molar mass and $N_A$ is Avogadro's constant.

\section{Derivation of the Axion Coupling Limits}
\label{app:coupling_conversion}
The expected number of axion-induced axioelectric events is
\begin{equation}
    S = \Phi_a\,\sigma_S(E_a,m_a,g_{ae})\,
    M\Delta T\,\varepsilon_d,
    \label{eq:expected_axion_events}
\end{equation}
where $\Phi_a$ is the axion flux at Earth, $M\Delta T$ is the detector exposure, and $\varepsilon_d$ is the detection efficiency. The specific axioelectric cross section $\sigma_S$ is expressed per unit target mass in $\mathrm{cm^2/g}$. For a target number density $n$ and material density $\rho$, it is related to the corresponding cross section by $\sigma_S=n\sigma/\rho$. 
Assuming negligible solar absorption and decay during propagation, the axion flux is
\begin{equation}
    \Phi_a =
    0.54\,\beta_a^3\,\Phi_{\nu_{pp}}\,
    \left(g_{aN}^{(3)}\right)^2,
\end{equation}
where $\beta_a=\sqrt{1-m_a^2/E_a^2}$ and $\Phi_{\nu_{pp}}$ is the solar pp-neutrino flux. The interaction cross sections scale as $g_{ae}^2$, so that
\begin{equation}
    \sigma_S(E_a,m_a,g_{ae})
    =
    g_{ae}^2\,\sigma_S(E_a,m_a,g_{ae}=1).
\end{equation}
Consequently,
\begin{equation}
    S =
    0.54\,\beta_a^3\,\Phi_{\nu_{pp}}\,
    \sigma_S(E_a,m_a,g_{ae}=1)\,
    M\Delta T\,\varepsilon_d\,
    \left|g_{aN}^{(3)}g_{ae}\right|^2.
\end{equation}
Given an upper limit $S_{\mathrm{lim}}$ on the number of signal events, it can be converted into a limit on the product of the coupling constants as follows:
\begin{equation}
    \left|g_{aN}^{(3)}g_{ae}\right|_{\mathrm{lim}}
    =
    \left[
    \frac{S_{\mathrm{lim}}}
    {0.54\,\beta_a^3\,\Phi_{\nu_{pp}}\,
    \sigma_S(E_a,m_a,g_{ae}=1)\,
    M\Delta T\,\varepsilon_d}
    \right]^{1/2}.
    \label{eq:coupling_limit}
\end{equation}
Evaluating the cross section at $g_{ae}=1$ factors out its coupling dependence.

\section{Sensitivity Estimate}
\label{appsens}
An approximate estimate of the sensitivity to the number of signal events, $s$, can be obtained by assuming Poisson statistics, with an expected total event count $\lambda=s+B$, where $s$ and $B$ denote the expected signal and background contributions, respectively. Under a Bayesian approach with a uniform prior on $\lambda$, the cumulative posterior probability for the total event rate, given an observation of $n=B$ events, is

\[
P(\lambda<s+B\mid n=B)
=\int_0^{s+B}\frac{\lambda^n e^{-\lambda}}{n!}\,d\lambda.
\]

Here, the observed event count is assumed to equal the expected background, corresponding to a background-only observation. The integral is the regularized lower incomplete gamma function. The sensitivity to the signal count $s$ is then obtained by inverting this cumulative probability for a chosen credibility level, such as 90\%.

\end{document}